\documentclass[11pt,letterpaper]{article}

\usepackage[T1]{fontenc}
\usepackage{lmodern}
\usepackage[margin=1in]{geometry}
\usepackage{amsmath,amsthm,amssymb}
\usepackage{graphicx,booktabs}
\usepackage{microtype}
\usepackage{titletoc}
\usepackage[authoryear,round]{natbib}
\usepackage{xurl}
\usepackage{xcolor}
\definecolor{linkblue}{HTML}{194E83}
\usepackage[colorlinks=true,allcolors=linkblue]{hyperref}
\hypersetup{
  pdftitle={Augmented Truncated Policy Gradients for Quickback Experiments},
  pdfauthor={William McCloskey, Wenqian Xing, Ashwinkumar Badanidiyuru, Eric Becker, Chris Harris, Stefan Wager, Ramesh Johari},
  pdfkeywords={switchback experiments, temporal interference, policy gradients, variance reduction, online marketplaces},
  bookmarksnumbered=true
}
\providecommand{\doi}[1]{\href{https://doi.org/#1}{doi:\,\nolinkurl{#1}}}
\defcitealias{johari2025estimation}{Johari, Peng and Xing (2025)}

\theoremstyle{plain}
\newtheorem{theorem}{Theorem}
\newtheorem{proposition}[theorem]{Proposition}
\newtheorem{corollary}[theorem]{Corollary}
\newtheorem{lemma}[theorem]{Lemma}
\theoremstyle{definition}
\newtheorem{assumption}{Assumption}
\newtheorem{example}[theorem]{Example}

\newcommand{\E}{\mathbb{E}}
\newcommand{\Var}{\operatorname{Var}}
\newcommand{\Cov}{\operatorname{Cov}}

\makeatletter
\newcommand{\authorfootnote}[1]{%
  \begingroup
  \renewcommand{\thefootnote}{}%
  \renewcommand{\@makefntext}[1]{\noindent##1}%
  \footnotetext[0]{#1}%
  \endgroup
}
\makeatother

\title{\bfseries Augmented Truncated Policy Gradients\\for Quickback Experiments}
\author{%
  William McCloskey$^{1}$ \quad
  Wenqian Xing$^{2}$ \quad
  Ashwinkumar Badanidiyuru$^{1}$\\[0.3em]
  Eric Becker$^{\dagger}$ \quad
  Chris Harris$^{\dagger}$ \quad
  Stefan Wager$^{2}$ \quad
  Ramesh Johari$^{2}$\\[0.7em]
  {\small $^{1}$Uber Technologies \qquad
  $^{2}$Stanford University}
}
\date{}

\begin{document}
\maketitle

\authorfootnote{\footnotesize\raggedright
$^{\dagger}$\,Work performed while the authors were at Uber Technologies.\\
Stefan Wager contributed to this research as a paid consultant for Uber Technologies.
This contribution was not part of his Stanford University duties or responsibilities.}

\begin{abstract}
\noindent Switchback experiments are widely used to evaluate marketplace interventions in the presence of interference.
Conventional switchbacks require the treatment-switching frequency to be simultaneously slow enough to mitigate carryover bias and fast enough to control variance and preserve operational flexibility; and as such choosing this treatment-switching frequency is challenging.
Quickback experiments are like conventional switchbacks, but re-randomize treatment much faster and at intervals too short for the marketplace to stabilize, e.g., every few minutes.
\citetalias{johari2025estimation} showed that a truncated policy gradient estimator could be used to identify an approximation to the global average treatment effect from quickbacks. Here, we consider an augmented truncated policy gradient (ATPG) estimator, which uses predictions of truncated returns based on the observed pre-assignment history as control variates. 
We characterize the variance reduction from augmentation, and extend asymptotic normality and valid confidence intervals to the augmented estimator with delayed outcomes.
For empirical validation, we conduct two-week quickback experiments in the Uber marketplace and evaluate the ATPG estimator across 48 metric--intervention pairs. With a strong predictor, the ATPG estimator gives confidence intervals a median 5.3 times narrower than without augmentation, and the resulting quickback analyses have comparable statistical properties to conventional analyses of status-quo switchback experiments and support similar operational decisions.
Our findings suggest that quickback experiments, combined with the ATPG estimator, offer a statistically comparable and operationally flexible alternative to conventional switchback experiments.

\end{abstract}

\section{Introduction}

Marketplaces are highly interconnected systems: for example, in a ride-hailing or delivery system, participants interact through a shared market state consisting of (at least) all currently outstanding ride requests and the locations of all available drivers. When a platform operator tests interventions in such systems, such as changes to operational policies, they must account for interactions between these units in the platform.  Notably, a treatment applied to one unit or one part of the system can alter congestion or subsequent activity in other units or other parts of the system. If the goal is to obtain an unbiased comparison of two counterfactual universes where the entire market is in treatment (resp., ``global treatment'') or control (resp., ``global control''), these {\em interference} effects (e.g., \citealp{blanchet2026conservative,li2026experimenting,li2022network,wager2021experimenting}) must be accounted for in any design and estimation approach.

What should the experimenter do?  Switchback experiments are a standard response to this problem, commonly used by ride-hailing and delivery platforms. Switchbacks alternate the entire marketplace between treatment and control over time \citep{bojinov2023design}.
These have the benefit of exposing the entire marketplace to treatment or control at once; in principle, this avoids interference due to interconnectedness.
Switchback experiments are not without their downsides, however. In general, switchback experiments suffer from {\em carryover} bias because of interference from temporal dependence in outcomes across switch points. Further, in the presence of nonstationarity, the designer must ensure that both treatment and control policies experience relatively balanced market conditions \citep{xiong2023bias}.

These considerations impact the choice of the switchback period length. In particular, longer assignment periods allow the system more time to evolve under each policy with less carryover from previous assignments, but reduce the number of switches within a fixed experimental horizon, potentially increasing estimation variance. Longer assignment periods also concentrate exposure: a marketplace participant may be active for only one or two long periods at a time, so their experience of an intervention is concentrated in those periods.
Shorter periods have the opposite profile: they spread an intervention more evenly across participants while providing more assignments and greater flexibility, but make carryover and temporal dependence more prominent.
Further, without careful tuning of the period length and subsequent estimation procedure, switchback experiment estimation can exhibit unfavorable trade-offs between carryover bias and estimation variance \citep{hu2022switchback,li2026experimenting}. These tensions are exacerbated when several interventions must be evaluated in the same marketplace \citep{xiong2023bias}. Taken together, in practice switchback experimentation remains more operationally complex than ``simple'' unit-level randomization.

\begin{figure}[!tp]
    \centering
    \includegraphics[width=0.95\linewidth]{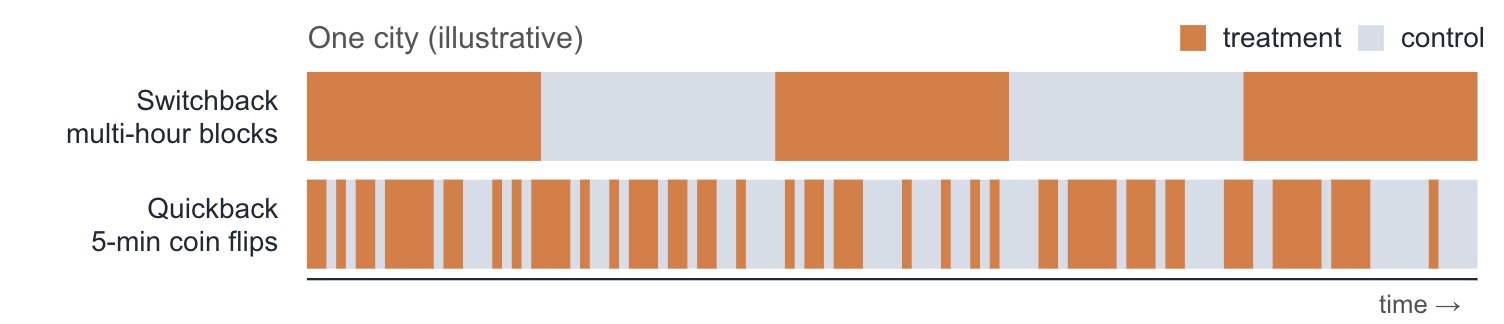}
    \caption{Illustrative switchback and quickback assignment schedules for one marketplace. The switchback alternates treatment and control in multi-hour blocks, whereas the quickback uses independent Bernoulli$(1/2)$ assignments every five minutes.}
    \label{fig:experiment-design}
\end{figure}

Motivated by these challenges, we consider an extreme alternative to conventional switchback experimentation: {\em quickback designs} that randomize treatment assignments at very short intervals (too short for the marketplace to stabilize), while accounting for the resulting temporal interference at the estimation stage.
Figure~\ref{fig:experiment-design} illustrates the two assignment schedules.
Recent work on {\em policy gradient estimation} suggests that such an approach may be feasible \citep{farias2022markovian,johari2025estimation}.

We start from the truncated policy gradient (TPG) estimator of \citet{johari2025estimation}, which sums outcomes over a finite horizon after each treatment assignment.
Shortening the horizon reduces variance at the cost of increased truncation bias.
In practice, however, a horizon long enough to keep the bias small can still leave the variance of TPG prohibitively large.
To address this limitation, we consider an \emph{augmented truncated policy gradient} (ATPG) estimator, which uses predictions of truncated returns based on the observed pre-assignment history as control variates to improve estimation precision.
As in augmented inverse probability weighting (AIPW), predictive augmentation preserves the expectation of the original estimator under conditional randomization, regardless of prediction accuracy \citep{lai2026estimating}.

An important consideration in constructing these predictions is that the underlying marketplace state is only {\em partially observed}.
While we model the underlying marketplace dynamics as Markovian, the observations need not be Markovian.
Therefore, past observations and treatment assignments may contain information about the marketplace that is not captured by current observations alone.
This motivates the use of {\em history-based prediction models}, e.g., transformers and time series models, to construct predictive baselines.

Our application at Uber raises a separate issue concerning how outcomes are attributed to time intervals.
For example, consider a food delivery order accepted by a driver during one treatment interval but subsequently batched with another order under a different treatment assignment.
If the outcome of interest is whether the order is eventually batched and this outcome is attributed to the order's acceptance time, then treatment assignments in later intervals may affect outcomes attributed to earlier intervals.
To accommodate such effects, we consider {\em two-sided truncation}, which extends the return window backward to capture the effects of current assignments on unresolved outcomes from earlier intervals.
This provides greater flexibility in choosing how outcomes are timestamped, and a suitable attribution convention allows us to use a narrower truncation window in our setting.

Finally, we apply the ATPG estimator with two-sided truncation in two-week production experiments at Uber and compare its performance with corresponding production switchback experiments. Across 48 metric--intervention pairs, ATPG confidence intervals are a median 5.3 times narrower than those of the unaugmented estimator, and the quickback experiments analyzed with ATPG achieve estimation performance comparable to production switchbacks, supporting similar operational decisions.
Our results suggest that rapid randomization, combined with the ATPG estimator, offers a statistically comparable and operationally flexible alternative to conventional switchback experiments.

\paragraph*{Related work}
Our work is related to the literature on switchback experiments under temporal interference.
Prior work studies experimental design and inference under finite-duration carryover \citep{bojinov2023design} and bias--variance trade-offs under mixing conditions \citep{hu2022switchback,blanchet2026conservative}.
Recent extensions address spatial interference, seasonality, covariate balancing, and other design challenges \citep{ni2026panel,ni2025switchback,ni2025rerandomization,zeng2026sequentially,xiong2023bias}.

Our work builds on the truncated policy gradient (TPG) estimator of \citet{johari2025estimation} for nonstationary Markovian systems, which uses truncated future outcomes to capture treatment effects propagated through state dynamics.
While we assume that the underlying marketplace dynamics are Markovian, our estimation procedure requires neither full observability of the marketplace state nor estimation of its transition kernels, relying instead on the observed marketplace history to construct predictive baselines for variance reduction.

The TPG estimator fits within a growing line of work that draws on policy gradient methods from reinforcement learning \citep{sutton1998reinforcement,marbach2001simulation} to estimate treatment effects under interference.
In stationary MDP environments, ``difference-in-Q'' estimators exploit differences in action-value functions (i.e., Q-functions) to estimate policy effects \citep{farias2022markovian,farias2023correcting}, while related methods extend first-order approximations to settings with network interference \citep{peng2025differences}.
Other approaches exploit structural assumptions, such as queueing dynamics, to estimate policy gradients under stochastic congestion \citep{li2026experimenting}, and extend results to dynamic policy-effect estimation under sequential unconfoundedness \citep{lai2026estimating,qiu2026reliability}.

The predictive augmentation used for ATPG is algorithmically a special case of the augmented sequential Riesz weighting approach of \citet{lai2026estimating}.
Conceptually, it is also related to control-variate methods for variance reduction in online experiments and policy-gradient estimation \citep{deng2013improving,greensmith2004variance}.
Closely related to our approach, \citet{cao2026decision} develop an orthogonal learning method for estimating differences in Q-functions and demonstrate variance reduction when applied to the TPG estimator in a ridesharing simulator.
Their work primarily focuses on learning state-dependent treatment effects for policy optimization, whereas our focus is on predictive augmentation for GATE estimation in randomized marketplace experiments.

\section{Model and Experimental Design}
\label{sec:model}

In this section, we introduce the marketplace dynamics and delayed outcomes, define our target estimand, the global average treatment effect (GATE), and describe the quickback design.

\subsection{Marketplace Dynamics}

\paragraph*{Time, state, and treatment}
Consider a marketplace operating over time intervals $t=1,\ldots,T$.
Let $S_t=(X_t, U_t)\in\mathcal S$ denote the {\em marketplace state} at the beginning of interval $t$, where $\mathcal S$ is a finite state space, $X_t$ denotes the observed components of the state, and $U_t$ denotes the unobserved components.
Let $W_t\in\{0,1\}$ indicate whether treatment or control is applied during that interval.
For example, on Uber Eats, $X_t$ may include observed summaries of driver availability and order activity, whereas $U_t$ may include unobserved marketplace conditions such as drivers' willingness to accept additional orders or restaurants' current food preparation progress.

\paragraph*{Transition kernels}
For each $t$, let $P_0^t$ and $P_1^t$ denote the control and treatment transition kernels.
Let $\mathcal O_t\subseteq\{1,\ldots,t-1\}$ denote the indices of outcomes observed before treatment assignment at interval $t$.
We define the observed pre-assignment history as
$$
    \mathcal H_t:=\sigma\bigl(X_{1:t},W_{1:t-1},\mathcal O_t,(Y_u)_{u\in\mathcal O_t}\bigr),
$$
and the full {\em pre-assignment history} as
$
    \mathcal F_t:=\mathcal H_t\vee\sigma(U_{1:t}).
$
Let $\rho$ denote the initial state distribution over $\mathcal S$, i.e., $S_1\sim\rho$.
We assume that the underlying marketplace state evolves as a time-inhomogeneous controlled Markov chain, i.e.,
$$
    \mathbb P\bigl(S_{t+1}=s'\mid\mathcal F_t,W_t=w\bigr)
    =P_w^t(S_t,s'),
    \qquad t=1,\ldots,T-1,
$$
for any $w\in\{0,1\}$.
We allow the transition kernels to vary over time to capture nonstationary marketplace dynamics (e.g., weather effects and congestion levels).

Our model can be viewed as a partially observable Markov decision process (POMDP), in which the actions correspond to treatment assignments and the Markovian assumption applies to the underlying state $S_t$ rather than the observed process $X_t$.
Past observations and treatment assignments may therefore provide information about the underlying marketplace state that is not captured by $X_t$ alone.
This motivates the use of the observed history $\mathcal H_t$ to construct predictive baselines for variance reduction.

We impose the following \emph{uniform mixing} condition on the transition kernels.
\begin{assumption}[Uniform mixing]
\label{ass:code-state}
There exists $\gamma\in(0,1)$ such that, for every $t<T$,
$w\in\{0,1\}$, and pair of probability distributions $\mu,\nu$
on $\mathcal S$,
\[
    \|\mu P_w^t-\nu P_w^t\|_{\mathrm{TV}}
    \le
    \gamma\|\mu-\nu\|_{\mathrm{TV}}.
\]
Here $\mu P_w^t$ is the distribution after one transition, and
$\|\mu-\nu\|_{\mathrm{TV}}
=\frac12\sum_{s\in\mathcal S}|\mu(s)-\nu(s)|$.
\end{assumption}
Under a common subsequent assignment sequence, this assumption ensures that differences between underlying state distributions {\em contract geometrically}, even when the transition kernels vary over time.
In particular, the mixing condition is imposed on the full marketplace state $S_t=(X_t,U_t)$.
Related assumptions have been used to study experiments with Markovian interference \citep{farias2022markovian,hu2022switchback,johari2025estimation,jia2026clustered}, reinforcement learning \citep{tsitsiklis1996analysis,kearns2002near}, and off-policy evaluation \citep{even2004experts,hu2023off}.
For general treatments of mixing in stochastic processes and Markov chains, see \citet{doukhan1994mixing,levin2017markov,wager2024causal}.

\subsection{Delayed Outcomes}
\label{sec:delayed-outcomes}
Let $Y_u\in\mathbb R$ denote the final marketplace outcome associated with units attributed to interval $u$ (e.g., orders accepted during that interval).
We assume that there exists a finite constant $M$ such that $|Y_u|\le M$ almost surely, uniformly over $u$ and $T$.
The outcome $Y_u$ may be determined or observed after interval $u$ and may depend on subsequent treatment assignments.
We model delayed outcomes through a fixed horizon $D\ge 0$, allowing $Y_u$ to depend on the underlying states and treatment assignments up to $D$ intervals after $u$.
To accommodate delayed outcomes near the end of the experiment, we extend the state process through time $T+D$ under a common continuation rule.\footnote{For $D\ge1$, the transition from $S_T$ to $S_{T+1}$ follows $P_{W_T}^T$, while subsequent transitions follow fixed Markov kernels independent of the treatment policy.}

\begin{assumption}[Bounded delay in rewards]
We assume that there is a fixed $0 \leq D < \infty$ such that
    $$
    \mathcal L(Y_u\mid S_{1:T+D},W_{1:T})
    =
    \mathcal L(Y_u\mid S_{u:u+D},W_{u:\min\{u+D,T\}}),
$$
where $\mathcal L$ denotes the conditional probability law.
We further assume that the outcomes $Y_1,\ldots,Y_T$ are conditionally independent given the full state and assignment trajectories, with conditional distributions invariant across assignment policies.
\end{assumption}

Such delayed outcomes arise naturally in marketplaces, as illustrated by the following example.

\begin{example}[Delayed batching on Uber Eats]
\label{ex:delayed-batching}
Consider an order accepted during interval $u<T$ but not yet batched.\footnote{Batching is when multiple orders are delivered together in a single trip.}
In interval $u+1$, a compatible order may arrive, with the final batching outcome influenced by the treatment assignment $W_{u+1}$.
For illustration, suppose that under treatment the original order is batched whenever a compatible order is available, whereas under control it remains unbatched.
If $Y_u$ indicates whether the original order is batched, then
$$
    Y_u=W_{u+1}\mathbf{1}\{\text{a compatible order is available in }S_{u+1}\}.
$$
Thus, the outcome attributed to interval $u$ depends on the subsequent treatment assignment $W_{u+1}$, corresponding to $D=1$ and $M=1$, even if the outcome $Y_u$ is observed later in practice.
\end{example}

\subsection{Global Average Treatment Effect}

We consider two assignment policies: the \emph{always-treatment} policy ($W_t=1$ for all $t$) and the \emph{always-control} policy ($W_t=0$ for all $t$).
Our target estimand is the \emph{global average treatment effect} (GATE), defined as
$$
    \tau:=\frac{1}{T}\sum_{u=1}^T
    \left(
    \E[Y_u\mid W_{1:T}=\mathbf{1}]
    -
    \E[Y_u\mid W_{1:T}=\mathbf{0}]
    \right),
$$
where $\mathbf{1}$ and $\mathbf{0}$ denote the always-treatment and always-control assignment sequences, respectively.
The expectations are evaluated under the corresponding fixed assignment policies, with the same initial state distribution $S_1\sim\rho$ and continuation rule.
This estimand measures the difference in expected average outcomes between the always-treatment and always-control policies.

\subsection{Quickback Experiment}

To estimate the GATE, we consider a design called a \emph{quickback experiment}, in which treatment is independently randomized at short intervals (e.g., every five minutes).
For $p\in(0,1)$, let $\pi_p$ denote the Bernoulli assignment policy, i.e.,
$$
    W_t\overset{\mathrm{i.i.d.}}{\sim}\operatorname{Bernoulli}(p),
    \qquad t=1,\ldots,T,
$$
where $W_t$ is independent of the full pre-assignment history $\mathcal F_t$, i.e., $\mathbb P_p(W_t=1\mid\mathcal F_t)=p$.\footnote{For predictive augmentation, we later allow predictors to depend on a larger observed information set $\mathcal I_t\supseteq\mathcal H_t$, provided $\mathbb P(W_t=1\mid\mathcal I_t)=1/2$; see Assumption~\ref{ass:code-adjustment}.}
Under this policy, the underlying state $S_t$ evolves according to the transition kernel $P_p^t=(1-p)P_0^t+pP_1^t$.
Throughout this paper, we focus exclusively on evenly randomized quickbacks with $p=1/2$.

We then define the {\em value function} $J(p)$ as the expected average marketplace outcome under the Bernoulli assignment policy $\pi_p$, i.e.,
$$
    J(p):=\frac{1}{T}\sum_{u=1}^T\E_p[Y_u],
    \qquad p\in[0,1],
$$
where $\E_p$ denotes expectation under policy $\pi_p$, with $p=0$ and $p=1$ corresponding to the always-control and always-treatment policies used to define the GATE, i.e., $\tau=J(1)-J(0)$.

The experiment generates a single observed data trajectory $(X_{1:T},W_{1:T},Y_{1:T})$, together with the observed pre-assignment histories $(\mathcal H_t)_{t=1}^T$.
Each outcome $Y_u$ is attributed to interval $u$ and followed to completion, even if observed after the experimental period.
Our goal is to estimate the GATE $\tau$ from these data without observing the full state trajectory $(S_t)_{t=1}^T$.

\section{Augmented Truncated Policy Gradient Estimator}

In this section, we introduce the augmented truncated policy gradient (ATPG) estimator, which uses predictions of truncated returns based on the observed pre-assignment history as control variates for variance reduction. Specifically, we consider a two-sided truncation to accommodate delayed outcomes in our application at Uber.
We begin by introducing the policy gradient estimator.

\begin{figure}[!tp]
    \centering
    \includegraphics[width=0.7\linewidth]{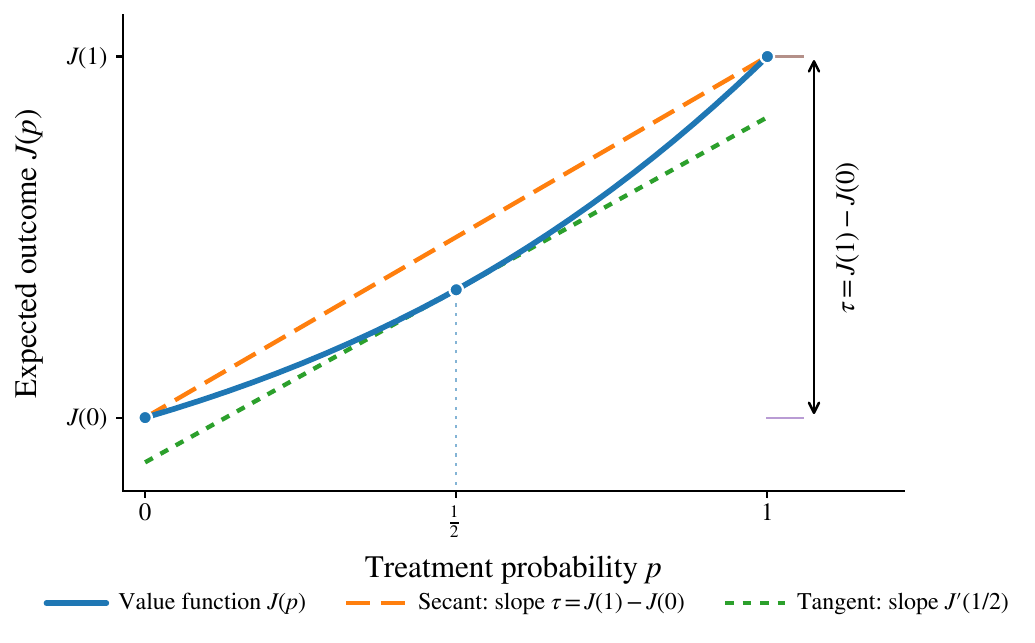}
    \caption{Illustration of the first-order approximation to the GATE. The secant slope $\tau=J(1)-J(0)$ is approximated by the local policy gradient $J'(1/2)$, corresponding to the tangent slope at $p=1/2$.}
    \label{fig:policy-gradient-approx}
\end{figure}

\paragraph*{Policy gradient estimator}
Under temporal interference, treatment assignments can affect subsequent outcomes through state dynamics, potentially inducing substantial bias in the difference-in-means (DM) estimator.
Following \citet{johari2025estimation}, we approximate the GATE using the local policy gradient at $p=1/2$, i.e.,
$$
    \tau=J(1)-J(0)\approx J'(1/2),
$$
as motivated by first-order Taylor expansions around $p=1/2$, illustrated in Figure~\ref{fig:policy-gradient-approx}.

Under the quickback design with $p=1/2$, define the \emph{inverse-propensity weight} $Z_t:=2(2W_t-1)$.
Differentiating the value function yields
\begin{equation}
    J'(1/2)=\frac{1}{T}\sum_{t=1}^T\sum_{u=1}^T\E[Z_tY_u],
    \qquad
    \E[Z_tY_u]=\E[Y_u\mid W_t=1]-\E[Y_u\mid W_t=0].
    \label{eq:code-gradient}
\end{equation}
For each pair of intervals $(t,u)$, the term $\E[Z_tY_u]$ measures the effect of the treatment assignment at time $t$ on the outcome attributed to interval $u$, averaging over all other assignments under the quickback design.
The policy gradient $J'(1/2)$ aggregates these effects over all pairs of intervals $(t,u)\in[T]^2$, where $[T]=\{1,\ldots,T\}$.
Appendix~\ref{app:code-score} gives the derivation.

The identity in \eqref{eq:code-gradient} motivates the following \emph{policy gradient estimator}:
$$
    \widehat\tau_{\mathrm{PG}}
    :=\frac{1}{T}\sum_{t=1}^T\sum_{u=1}^T Z_tY_u,
    \qquad
    \E[\widehat\tau_{\mathrm{PG}}]=J'(1/2).
$$
Remarkably, the policy gradient identity follows from the randomized assignment mechanism and does not require full observability of the marketplace state $(S_t)_{t=1}^T$.
Although unbiased for the policy gradient, this estimator can have substantial variance because it includes all $T^2$ assignment--outcome pairs, including many with negligible or zero causal effects.\footnote{For example, if $Y_u=c$ for all $u$, then $J'(1/2)=0$, but $\Var(\widehat\tau_{\mathrm{PG}})=4c^2T$.}
This motivates truncating the outcome window associated with each treatment assignment.

\paragraph*{Truncated policy gradient estimator}
To reduce variance, the truncated policy gradient (TPG) estimator of \citet{johari2025estimation} retains outcomes within a finite horizon after each treatment assignment.
For a fixed integer horizon $0\le k\le T-1$, define the {\em forward truncated return} as
$$
    G_t^+:=\sum_{u=t}^{\min\{T,t+k\}}Y_u.
$$
More generally, let $G_t$ denote the truncated return associated with assignment $W_t$, with $G_t=G_t^+$ for the forward truncation considered above.
The corresponding truncated policy gradient estimator is
$$
    \widehat\tau_0:=\frac{1}{T}\sum_{t=1}^T Z_tG_t.
$$
The estimator approximates the policy gradient by retaining assignment--outcome pairs within a truncation horizon of length $k$. While increasing $k$ reduces the contribution of omitted downstream effects to the bias bound, it does not necessarily reduce the overall bias relative to the GATE.
In practice, choosing $k$ large enough to capture the relevant downstream treatment effects may still leave the estimator with substantial variance.

\paragraph*{Predictive augmentation}
To further improve estimation precision, we introduce a {\em predictive baseline} $f_t$ for the truncated return $G_t$.
Recall that the underlying marketplace state $S_t=(X_t, U_t)$ is only partially observed.
Since the observed process $X_t$ need not be Markovian, the observed history $\mathcal H_t$ may contain additional information relevant to predicting $G_t$ beyond the current observation $X_t$.
We therefore allow the baseline to depend on the observed pre-assignment history, without requiring recovery of the unobserved state or estimation of the transition kernels.

More generally, let $(\mathcal I_t)_{t=1}^T$ be a filtration representing the information available to the experimenter before assignment $W_t$, with $\mathcal H_t\subseteq\mathcal I_t$.
The information set $\mathcal I_t$ may also include additional information, such as independent training data used to construct the predictive baseline.
We impose the following assumption for valid predictive augmentation.

\begin{assumption}[Valid predictive augmentation]
\label{ass:code-adjustment}
For each $t$, the baseline $f_t$ is $\mathcal I_t$-measurable, with $\E[f_t^2]<\infty$, and
$
    \mathbb P(W_t=1\mid\mathcal I_t)=\frac12.
$
\end{assumption}

We define the \emph{augmented truncated policy gradient} (ATPG) estimator as\footnote{\citet{lai2026estimating} consider doubly-robust estimators in a similar setting, but based on the AIPW form with different predictors depending on whether $W_t=0$ or 1 \citep{robins1994estimation}. One can verify, however, that in the case of randomized experiments with $p = 1/2$, the simple control-variate form below with $f_t$ set to the average of the two per-action predictions is equivalent to the AIPW-form estimator \citep[e.g.,][Section 5]{fu2026covariate}.}
\begin{equation}
    \widehat\tau_f:=\frac{1}{T}\sum_{t=1}^T Z_t(G_t-f_t).
    \label{eq:ATPG}
\end{equation}
Under Assumption~\ref{ass:code-adjustment}, the measurability of $f_t$ and $\E[Z_t\mid\mathcal I_t]=0$ imply
\begin{equation}
\label{eq:unbias}
        \E[Z_tf_t]=\E\bigl[f_t\E[Z_t\mid\mathcal I_t]\bigr]=0.
\end{equation}
Therefore, adding predictive augmentation preserves the expectation of the truncated estimator, i.e., $\E[\widehat\tau_f]=\E[\widehat\tau_0]$, regardless of prediction accuracy.
The augmentation term acts as a {\em control variate}, aiming to remove predictable fluctuations in marketplace returns without introducing additional bias.
We note that \eqref{eq:unbias} follows from conditional randomization alone and does not rely on the Markov or mixing assumptions on the underlying marketplace dynamics.
The extent of variance reduction depends on both prediction accuracy and temporal covariance, as we show in the next section.

\begin{figure}[!tp]
    \centering
    \includegraphics[width=\linewidth]{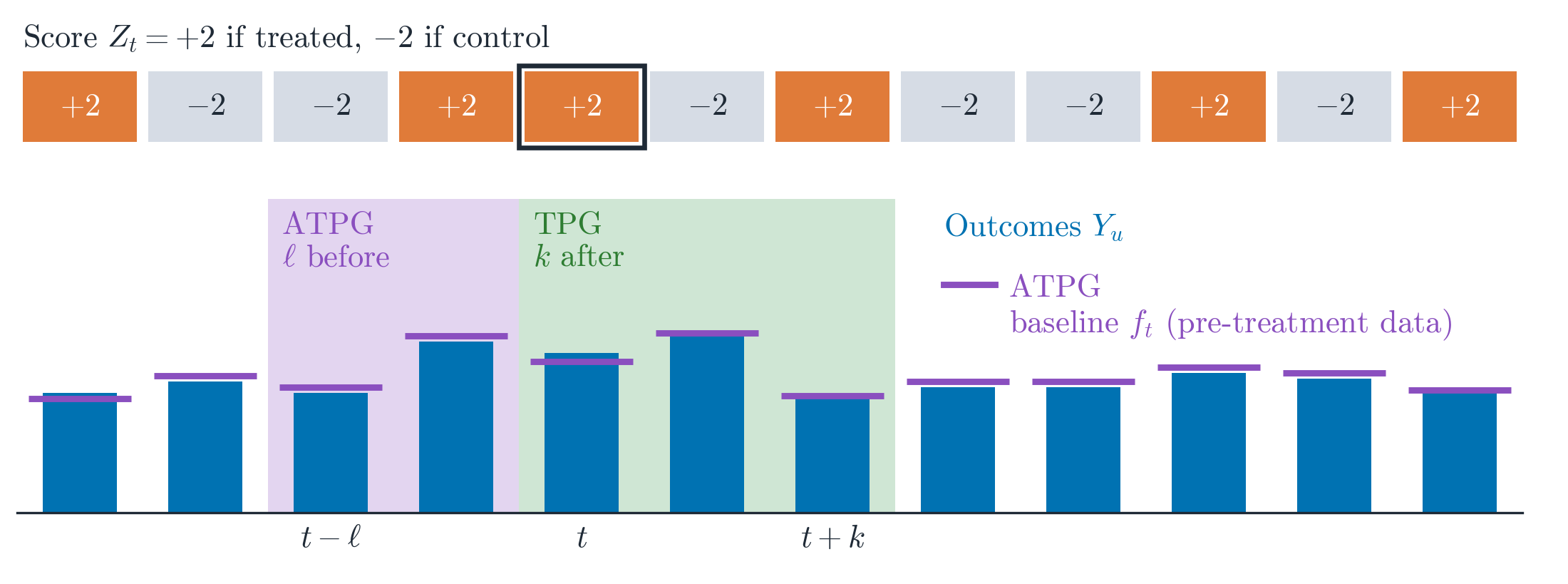}
    \caption{Illustration of the ATPG estimator with two-sided truncation. Forward truncation is shown in green, whereas backward truncation is shown in purple.}
    \label{fig:ATPG-visualization}
\end{figure}

\paragraph*{Two-sided truncation}
The choice of truncation window depends on how outcomes are attributed to time intervals.
With delayed outcomes, an assignment at time $t$ can affect not only subsequent outcomes through state dynamics but also unresolved outcomes attributed to earlier intervals.
To accommodate such effects in our application at Uber, we consider a \emph{two-sided truncation window}.

For fixed integer horizons $0\le k,\ell\le T-1$, define the two-sided truncated return as
\begin{equation}
    G_t:=\sum_{u=\max\{1,t-\ell\}}^{\min\{T,t+k\}}Y_u.
    \label{eq:code-return}
\end{equation}
The forward horizon $k$ captures effects on subsequent outcomes, whereas the backward horizon $\ell$ captures effects on unresolved outcomes from earlier intervals.
The ATPG estimator with two-sided truncation is obtained by using this return in \eqref{eq:ATPG}, with the baseline $f_t$ predicting the corresponding two-sided return (we emphasize that even though $G_t$ depends on past outcomes, $f_t$ itself can depend on contexts $X_s$ up to $s = t$).
Figure~\ref{fig:ATPG-visualization} illustrates two-sided truncation and predictive augmentation.

For the remainder of the paper, we consider this more general truncated return, with $\ell=0$ corresponding to forward truncation only.\footnote{When $D=0$ and $\ell=0$, the unaugmented estimator $\widehat\tau_0$ recovers the original TPG estimator in \citet{johari2025estimation}. When $k=\ell=0$, it reduces to the standard Horvitz--Thompson estimator based on contemporaneous outcomes.}

\section{Bias and Variance Analysis}

In this section, we analyze the bias and variance of the proposed ATPG estimator. We first bound its bias relative to the global average treatment effect (GATE), then characterize how its sampling variance scales with the experiment length and truncation horizons. Then, we analyze how predictive augmentation helps reduce the variance. The first two theoretical results extend the analysis of \citet{johari2025estimation} to two-sided truncation under delayed outcomes, and the third characterizes the role of augmentation. Proofs and explicit constants are provided in Appendix~\ref{app:code-theory}.

\paragraph*{Notation}
For our analysis, define the kernel deviation $\delta=\max_{t<T,\;s\in\mathcal S}\|P_1^t(s,\cdot)-P_0^t(s,\cdot)\|_{\mathrm{TV}}$, with $\delta=0$ if $T=1$, and let $x_+=\max\{x,0\}$.
Specifically, the kernel deviation $\delta$ measures the immediate impact of treatment on the next full-state distribution. The mixing parameter $\gamma$ then determines how quickly this impact fades over time. Together, $\delta/(1-\gamma)$ captures the cumulative impact of treatment on marketplace dynamics.

\paragraph*{Bias and variance bounds}
In our following analysis, we assume that the truncation horizons $k$ and $\ell$ are fixed. If they are selected using independent data, the results are interpreted conditionally on those data and the selected horizons.

\begin{theorem}[Bias bound]
\label{thm:code-gate-bias}
Under Assumptions~\ref{ass:code-state}--\ref{ass:code-adjustment}, with $M$ as defined in Section~\ref{sec:delayed-outcomes}, we have
\begin{equation}
 \begin{aligned}
 &|\E[\widehat\tau_f]-\tau|\\
 &\quad=O\!\left(M\left[
 \frac{\delta^2(1-\gamma^k)}{(1-\gamma)^2}
 +\frac{\delta(\gamma^k+\min\{D,1\})}{1-\gamma}
 +(D-\ell)_++\sqrt{(D-1)_+}
 \right]\right).
 \end{aligned}
 \label{eq:code-gate-bias}
\end{equation}
\end{theorem}
Specifically, when $D=0$, the bound recovers the bias order of the original TPG estimator \citep{johari2025estimation}.

The bound captures several sources of bias. The first term $\delta^2(1-\gamma^k)/(1-\gamma)^2$ arises from approximating the GATE by a local policy gradient, while $\delta\gamma^k/(1-\gamma)$ controls omitted forward carryover and decreases geometrically with the forward truncation size $k$. The term $(D-\ell)_+$ captures the omitted effects of later assignments on earlier outcomes, which vanish when $\ell\ge D$.
The remaining terms account for bias from delayed outcomes.
The explicit bound in Appendix~\ref{app:code-theory} provides a sharper dependence on $k$.

\begin{theorem}[Variance bound]
\label{thm:code-variance}
Under the conditions of Theorem~\ref{thm:code-gate-bias}, suppose $|f_t|\le M(k+\ell+1)$ almost surely for every $t$. Then
\begin{equation}
 \Var(\widehat\tau_f)
 =O\!\left(
 \frac{M^2(k+\ell+1)}{T}
 \left[k+\max\{\ell,D\}+\frac1{1-\gamma}\right]
 \right).
 \label{eq:code-variance-bound}
\end{equation}
\end{theorem}

Theorem~\ref{thm:code-variance} shows that the variance decreases at the expected rate of $O(T^{-1})$ when $k$, $\ell$, $D$, and $M$ are fixed and the mixing rate $\gamma < 1$.
For each assignment, the two-sided truncation window contains at most $k+\ell+1$ outcomes.
The remaining terms account for outcome dependence; nearby contributions share assignments or system states, while dependence between sufficiently separated contributions decays geometrically.
Delayed outcomes can depend on assignments beyond the retained backward window when $D>\ell$, explaining the role of $\max\{\ell,D\}$. The geometric tail contributes the factor $(1-\gamma)^{-1}$.

Predictions $f_t$ can be clipped to satisfy the bound without affecting the estimator's expectation.
Since $\tau$ is deterministic, $\Var(\widehat\tau_f-\tau)=\Var(\widehat\tau_f)$.
Therefore, adding the variance bound and the squared bias bound gives a GATE mean-squared-error (MSE) bound.
Together, the bounds explain {\em the role of truncation}, i.e., longer windows capture more treatment effects but admit more outcome variation and temporal dependence. In particular, extending the backward truncation window $\ell$ beyond $D$ adds terms with zero expected causal contribution but may still increase variance.

\paragraph*{Variance reduction}
We characterize the variance reduction achieved through predictive augmentation in the following theorem.
\begin{theorem}[Variance reduction]
\label{thm:code-variance-reduction}
Under Assumption~\ref{ass:code-adjustment},
\begin{equation}
\begin{aligned}
&\Var(\widehat\tau_0)-\Var(\widehat\tau_f)\\
&\quad=\underbrace{
\frac{4}{T^2}\sum_{t=1}^T
\left\{\E[G_t^2]-\E[(G_t-f_t)^2]\right\}
}_{\text{Prediction gain}}+\underbrace{
\frac{2}{T^2}\sum_{\substack{s,t=1\\s\ne t}}^T
\operatorname{Cov}(Z_sG_s,Z_tf_t)
}_{\text{Cross-time covariance}}.
\end{aligned}
\label{eq:code-control-gain}
\end{equation}
\end{theorem}
Here, the first term measures the reduction in squared return-prediction error relative to the zero predictor (i.e., $f_t \equiv 0 $), while the second captures cross-time covariances (which may be negative). Therefore, the ATPG estimator achieves variance reduction when the prediction gain outweighs the possible negative cross-time covariance.

In particular, predictive augmentation aims to reduce variance by removing predictable variation in marketplace returns. Although more accurate predictions reduce the variance of individual augmented contributions, the overall variance also depends on temporal covariance between contributions. Thus, least-squares return prediction is a natural objective, but improved prediction accuracy does not necessarily guarantee greater variance reduction for the full ATPG estimator.

The following proposition characterizes the optimal predictive baseline when the objective is to minimize the variance of the full ATPG estimator, given the available pre-assignment information.
\begin{proposition}[Variance-optimal augmentation]
\label{prop:code-optimal-baseline}
Fix the filtration $(\mathcal I_t)_{t=1}^T$ in Assumption~\ref{ass:code-adjustment}. Among all square-integrable baselines $f_t$ that are $\mathcal I_t$-measurable, the unique variance-minimizing baseline is
\begin{equation}
    f_t^\ast
    =\frac14\E\!\left[Z_t\sum_{s=1}^T Z_sG_s\,\middle|\,\mathcal I_t\right].
    \label{eq:code-optimal-baseline}
\end{equation}
Moreover, for any admissible baseline $f$,
\begin{equation}
    \Var(\widehat\tau_f)
    =\Var(\widehat\tau_{f^\ast})
    +\frac4{T^2}\sum_{t=1}^T\E[(f_t-f_t^\ast)^2].
    \label{eq:code-optimal-baseline-variance}
\end{equation}
\end{proposition}

To understand the optimal augmentation, we can decompose $f_t^\ast$ as
\begin{equation}
 f_t^\ast
 =\E[G_t\mid\mathcal I_t]
 +\frac14\sum_{s\ne t}\E[Z_tZ_sG_s\mid\mathcal I_t],
 \label{eq:code-optimal-baseline-decomposition}
\end{equation}
where the first term is the conditional-mean return predictor, while the second accounts for temporal dependence across score contributions. Thus, the best predictor of $G_t$ need not minimize the variance of the full ATPG estimator. The conditional-mean predictor $f_t = \E[G_t\mid\mathcal I_t]$ is optimal only when the cross-time correction is zero.

Proposition~\ref{prop:code-optimal-baseline} provides a control-variate interpretation of the optimal baseline: it removes the variation in the full score sum that can be explained by admissible controls. This result is closely related to classical optimal-baseline results for policy gradients \citep[Section~5]{greensmith2004variance}, but directly accounts for temporal covariance by minimizing the variance of the full estimator. Moreover, \eqref{eq:code-optimal-baseline-variance} quantifies the variance cost of using a suboptimal baseline in terms of its squared distance from the optimal baseline.

\begin{corollary}
\label{cor:code-attainable-gain}
Under the conditions of Proposition~\ref{prop:code-optimal-baseline}, for any admissible baseline $f_t$,
\begin{equation*}
\begin{aligned}
    \Var(\widehat\tau_0)-\Var(\widehat\tau_f)
    ={}&\underbrace{\frac4{T^2}\sum_{t=1}^T\E[(f_t^\ast)^2]}_{\text{Attainable variance reduction}}
    -\underbrace{\frac4{T^2}\sum_{t=1}^T\E[(f_t-f_t^\ast)^2]}_{\text{Approximation error}}.
\end{aligned}
\end{equation*}
\end{corollary}
Corollary~\ref{cor:code-attainable-gain} shows that the variance reduction achieved by predictive augmentation is determined by how well the baseline $f_t$ approximates the variance-optimal baseline $f_t^\ast$.
The result follows by applying \eqref{eq:code-optimal-baseline-variance} to both the zero baseline and the baseline $f_t$, and taking their difference.
In particular, augmentation reduces variance whenever the baseline is closer to the optimal baseline than the zero predictor in aggregate squared error. Since augmentation preserves the estimator's expectation, the same reduction also applies to the mean-squared error relative to the GATE.

\paragraph*{Implications for empirical evaluation}
These theoretical results provide important guidance for our empirical analysis. Specifically, the bias and variance bounds (Theorems~\ref{thm:code-gate-bias} and \ref{thm:code-variance}) highlight the importance of choosing truncation windows that capture the relevant treatment effects without introducing excessive variance.
The variance-reduction results (Theorem~\ref{thm:code-variance-reduction} and Proposition~\ref{prop:code-optimal-baseline}) explain how predictive augmentation can substantially improve the precision of ATPG, while emphasizing that prediction accuracy alone does not determine the overall variance reduction. As we show in our empirical evaluation, more accurate predictive baselines (e.g., transformer-based models) can still lead to substantial variance reductions in practice.

\section{Statistical Inference}
\label{sec:code-inference}

Although treatment assignments in quickback experiments are independently Bernoulli randomized by design, the contributions to the ATPG estimator are dependent over time due to overlapping two-sided truncation windows and the underlying marketplace state dynamics.
In this section, we establish asymptotic normality of the ATPG estimator and develop methods for conservative variance estimation that account for this temporal dependence.

\paragraph*{Notation} Throughout this section, we consider the asymptotic regime $T\to\infty$ with $k$, $\ell$, and $D$ held fixed.
Specifically, we define the {\em augmented score} $\psi_t$ as
$$
 \psi_t=Z_t(G_t-f_t),\qquad
 \mu_t=\E[\psi_t],\qquad
 V_T=\Var(\widehat\tau_f).
$$
Therefore, one can write $\widehat\tau_f=T^{-1}\sum_t\psi_t$. By Assumption~\ref{ass:code-adjustment}, we have $T^{-1}\sum_t\mu_t=\E[\widehat\tau_f]=\E[\widehat\tau_0]$. Our inference results focus on this {\em truncated-gradient target}, as valid inference for the GATE also requires controlling the approximation bias.
Equation~\eqref{eq:code-gate-inference} in Appendix~\ref{app:code-inference} gives a sufficient condition for extending the coverage statements to the GATE.

\paragraph*{Regularity conditions}
We then impose the following regularity assumption on the augmented scores, which controls their temporal dependence and ensures a nondegenerate asymptotic variance.

\begin{assumption}[Uniform strong mixing and variance regularity]
\label{ass:code-inference}
For the augmented scores $(\psi_t)_{t=1}^T$, define the strong mixing coefficients
\[
    \alpha_T(h)=
    \sup_{1\le m\le T-h}
    \sup_{\substack{A\in\sigma(\psi_1,\ldots,\psi_m)\\
    B\in\sigma(\psi_{m+h},\ldots,\psi_T)}}
    \left|\mathbb P(A\cap B)-\mathbb P(A)\mathbb P(B)\right|,
    \qquad 1\le h<T.
\]
There exist constants $C_\psi,C_\alpha<\infty$ and $\gamma_\alpha\in(0,1)$, independent of $T$, such that
\[
    |\psi_t|\le C_\psi \quad \text{almost surely},
    \qquad
    \alpha_T(h)\le C_\alpha\gamma_\alpha^h
\]
for all $t$, $T$, and $h$ in their respective ranges.
Moreover, $\liminf_{T\to\infty} TV_T>0$.
\end{assumption}
In Assumption~\ref{ass:code-inference}, the strong mixing (or $\alpha$-mixing) condition ensures that augmented scores $\left(\psi_t\right)_{t=1}^T$ become less dependent at least at a geometric rate as the time gap between them increases. For general treatments of strong mixing, we refer readers to \citet{doukhan1994mixing,bradley2005basic}.
The boundedness condition ensures that individual scores remain bounded, while $\liminf_{T\to\infty} TV_T>0$ ensures that the variance of the ATPG estimator does not decrease faster than $1/T$.
Note that this assumption allows for time-varying score means and covariances without requiring $TV_T$ to converge.

A natural question is when the augmented scores $\left(\psi_t\right)_{t=1}^T$ satisfy the boundedness and mixing conditions in Assumption~\ref{ass:code-inference}.
The following proposition shows that, under our marketplace model in Section~\ref{sec:model} and Assumption~\ref{ass:code-state}, these conditions hold for bounded predictors that use only a fixed window of pre-assignment information.

\begin{proposition}[Finite-memory predictors]
\label{prop:code-score-mixing}
Under the model in Section~\ref{sec:model} and Assumption~\ref{ass:code-state}, suppose that the predictor $f_t$ depends only on a fixed-length window of observed state components and past assignments.
Specifically, for a fixed integer $r\ge0$, suppose
\[
    f_t=g_{t,T}\!\left(X_{\max\{1,t-r\}:t},W_{\max\{1,t-r\}:t-1}\right),
    \qquad \sup_{t,T}\|g_{t,T}\|_\infty<\infty,
\]
where $g_{t,T}$ are deterministic functions.
Then the augmented scores satisfy the boundedness and strong mixing conditions in Assumption~\ref{ass:code-inference}.
\end{proposition}

\noindent\emph{Proof sketch.} Under the conditions of Proposition~\ref{prop:code-score-mixing}, let $F=\sup_{t,T}\|g_{t,T}\|_\infty$ and $L=\max\{r,\ell\}+k+D+1$. The proof gives
\[
    |\psi_t|\le 2\{M(k+\ell+1)+F\},
    \qquad
    \alpha_T(h)\le \gamma^{(h-L)_+}
    \le \gamma^{-L}\gamma^h.
\]
Thus, under our delayed-outcome model, the augmented scores inherit a geometric mixing bound from the underlying marketplace state when the predictor uses a fixed window of observations and assignments. The predictor and outcome windows introduce a fixed period of overlap, after which dependence decays at least at the rate given by the state contraction bound.\hfill$\square$

For a history-dependent predictor, however, state mixing alone does not guarantee score mixing, as the predictor may still depend on early assignments long after their effects on the marketplace state have faded. We therefore state the inference condition directly for the augmented scores. The variance nondegeneracy condition $\liminf_{T\to\infty}TV_T>0$ remains a separate requirement.\footnote{Neither the finite-memory condition on the predictors nor the strong mixing condition on the augmented scores is required for the finite-sample variance bound in Theorem~\ref{thm:code-variance}.} Appendix~\ref{app:code-fitted-predictors} gives a counterexample and an alternative sufficient condition for inference with centered variance estimation based on approximation by a regular reference predictor.

In what follows, we first introduce the Newey--West variance estimator and establish conditions for consistent estimation of the sampling variance of the ATPG estimator.
We then show that a simpler and more practical uncentered version, used in our empirical evaluation at Uber, provides asymptotically conservative inference without the need to estimate time-varying score means.

\paragraph*{Consistent variance estimation}
For estimates $\widehat\mu_t$ of the score means and a deterministic integer bandwidth $1\le H_T\le T$, define the Newey--West estimator with Bartlett weights:
\begin{equation}
 \widehat V(\widehat\mu)
 =\frac1{T^2}\sum_{|j|<H_T}\left(1-\frac{|j|}{H_T}\right)
   \sum_{1\le t,t-j\le T}
   (\psi_t-\widehat\mu_t)(\psi_{t-j}-\widehat\mu_{t-j}).
 \label{eq:nw}
\end{equation}
We note that the uncentered estimator is the special case $\widehat V(0)$, obtained by setting every $\widehat\mu_t$ to zero. The following theorem establishes a CLT for the ATPG estimator, and provides sufficient conditions on the bandwidth and score mean estimates for consistent variance estimation.

\begin{theorem}[Asymptotic normality and consistent variance estimation]
\label{thm:code-inference}
Under Assumptions~\ref{ass:code-adjustment} and \ref{ass:code-inference}, as $T\to\infty$,
\begin{equation}
    \frac{\widehat\tau_f-\E[\widehat\tau_f]}{\sqrt{V_T}}
    \xrightarrow{d}N(0,1).
    \label{eq:code-clt}
\end{equation}
If, in addition, the bandwidth $H_T$ and the score mean estimates $\widehat\mu_t$ satisfy
\begin{equation}
    H_T\to\infty,\qquad \frac{H_T^2}{T}\to0,\qquad
    \frac{H_T}{T}\sum_{t=1}^T(\widehat\mu_t-\mu_t)^2
    \xrightarrow{p}0,
    \label{eq:code-hac-conditions}
\end{equation}
then the variance estimator is relatively consistent, and the studentized ATPG estimator is asymptotically normal, i.e.,
\begin{equation}
    \frac{\widehat V(\widehat\mu)}{V_T}\xrightarrow{p}1,
    \qquad
    \frac{\widehat\tau_f-\E[\widehat\tau_f]}
    {\sqrt{\widehat V(\widehat\mu)}}
    \xrightarrow{d}N(0,1).
    \label{eq:code-studentized}
\end{equation}
Consequently, for any fixed $\alpha\in(0,1)$, the confidence interval $\widehat\tau_f\pm z_{1-\alpha/2}\sqrt{\widehat V(\widehat\mu)}$ has asymptotic coverage $1-\alpha$ for $\E[\widehat\tau_0]$, where $z_{1-\alpha/2}$ is the corresponding standard normal quantile.
\end{theorem}
Theorem~\ref{thm:code-inference} shows that, despite temporal dependence and nonstationarity, the sampling distribution of the ATPG estimator can still be approximated by a normal distribution as the experiment length increases.
To construct valid confidence intervals, the bandwidth $H_T$ needs to {\em grow sufficiently slowly} with $T$, and the score means $\mu_t$ need to be {\em estimated with sufficient accuracy}.
The simplest approach to estimating these means is to center the scores by their sample mean, i.e., set $\widehat\mu_t=\widehat\tau_f$ for every $t$.
Under the bandwidth conditions in~\eqref{eq:code-hac-conditions}, this yields a consistent variance estimator whenever
\begin{equation}
    \frac{H_T}{T}\sum_{t=1}^T
    \bigl(\mu_t-\E[\widehat\tau_f]\bigr)^2\longrightarrow0.
    \label{eq:code-mean-stability}
\end{equation}
In particular, this condition holds when the score means $\left(\mu_t\right)_{t=1}^T$ are constant over time, even if their covariances vary.
When the score means vary substantially over time, one may instead estimate them using local averages or averages across periods with similar seasonal patterns.
In Appendix~\ref{app:code-centering}, we provide sufficient conditions under which these approaches yield consistent variance estimation.

In practice, however, accurately estimating the time-varying score means $\left(\mu_t\right)_{t=1}^T$ can be challenging, especially when only a single trajectory of data is observed.
In general, although one can use weekly or seasonal averages to estimate these means, doing so requires additional assumptions about how treatment effects vary over time, which may be hard to justify as well.
For statistical inference, however, consistent variance estimation is not necessary as long as the resulting confidence intervals achieve at least the nominal coverage asymptotically.
This motivates a simpler and more practical approach to constructing {\em conservative confidence intervals} without estimating the score means.

\paragraph*{Conservative variance estimation}
We consider the uncentered Newey--West estimator $\widehat V(0)$, obtained by setting $\widehat\mu_t=0$ for every $t$.
The following proposition shows that, under the same bandwidth conditions as in Theorem~\ref{thm:code-inference}, the uncentered estimator yields {\em asymptotically conservative} confidence intervals even when it does not consistently estimate the sampling variance.

\begin{proposition}[Conservative inference without centering]
\label{prop:code-nw-uncentered}
Under Assumptions~\ref{ass:code-adjustment} and \ref{ass:code-inference}, suppose that the bandwidth satisfies $H_T\to\infty$ and $H_T^2/T\to0$.
Then
\begin{equation}
    T\{\widehat V(0)-V_T\}
    =
    \underbrace{
    \frac1T\sum_{s,t=1}^T
    \left(1-\frac{|t-s|}{H_T}\right)_+\mu_s\mu_t
    }_{=:Q_T}
    +o_p(1),
    \label{eq:code-nw-uncentered}
\end{equation}
where $Q_T\ge0$ by the positive semidefiniteness of the Bartlett kernel.
Consequently, for any $\varepsilon>0$,
\[
    \mathbb P\{\widehat V(0)\ge(1-\varepsilon)V_T\}\longrightarrow1.
\]
Moreover, the variance estimator is relatively consistent, i.e., $\widehat V(0)/V_T\xrightarrow{p}1$, if and only if $Q_T\to0$.
Consequently, for any fixed $\alpha\in(0,1)$, the confidence interval $\widehat\tau_f\pm z_{1-\alpha/2}\sqrt{\widehat V(0)}$ is asymptotically conservative, with coverage of at least $1-\alpha$ for $\E[\widehat\tau_0]$.
\end{proposition}
The intuition behind Proposition~\ref{prop:code-nw-uncentered} is that, without centering, the Newey--West estimator captures not only the temporal covariances of the scores but also the products of their means.
Although individual products $\mu_s\mu_t$ can be negative, their weighted sum $Q_T$ is always nonnegative because the Bartlett kernel is positive semidefinite.
Thus, leaving the scores uncentered may inflate the variance estimate but does not lead to asymptotic undercoverage.
For example, if $\mu_t=\mu\ne0$ for all $t$, then $Q_T\sim H_T\mu^2$, illustrating how the variance inflation can increase with the bandwidth.
This is the price we pay for not having to estimate the time-varying score means.
Appendix~\ref{app:code-nw-jackknife} discusses the connection between our approach to conservative inference and the Neyman Jackknife of \citet{park2026neyman}.

\paragraph*{Practical implementation}
The truncation horizons $(k,\ell)$ determine which treatment effects are captured by the ATPG estimator, while the bandwidth $H_T$ determines how far back we account for temporal dependence when estimating its variance.
To choose the bandwidth $H_T$, a natural starting point is to include all lags over which the truncated returns overlap. Specifically, $G_t$ and $G_{t+j}$ share outcomes whenever $|j|\le k+\ell$. Since the Bartlett weights in~\eqref{eq:nw} are positive only for $|j|<H_T$, this requires $H_T\ge k+\ell+1$.

In our empirical evaluation at Uber, we allow for two additional lags to account for potential dependence through persistent marketplace states, yielding $H=k+\ell+3=10$. We compute the uncentered Newey--West estimator $\widehat V(0)$ separately for each city.
In practice, we recommend checking the sensitivity of the estimated standard errors to larger bandwidths, particularly when marketplace dynamics are persistent.
Appendix~\ref{app:code-centering} provides a bandwidth selection rule that also satisfies our asymptotic conditions as the experiment length grows.

\section{Empirical Evaluation at Uber}

Uber routinely runs switchback experiments to evaluate marketplace interventions. Because these interventions can affect driver availability and subsequent orders, treatment effects may persist beyond the assignment interval.
Production switchbacks therefore typically use multi-hour treatment blocks to account for temporal interference.
In this section, we evaluate whether quickback experiments with much shorter assignment intervals can achieve comparable estimation performance using ATPG.

\paragraph*{Marketplace metrics}
We evaluate both experimental approaches across a panel of key marketplace metrics commonly used for operational decisions at Uber Eats.
These metrics span four categories: volume and revenue, speed and reliability, driver efficiency, and the Chronos long-term value composite \citep{qiu2026reliability}.
Each metric is constructed from aggregated order-level outcomes or ratios of such aggregates.
These metrics are internal experimental measures and do not correspond to Uber's reported financial results.

We attribute each order's final outcome to the interval $u$ in which a driver marks the order as accepted, rather than when the order is requested.
This \emph{acceptance-time attribution} defines the interval-level outcome $Y_u$ in our model, even if the outcome is determined or observed later.
This attribution convention allows for shorter truncation windows by aligning outcome timestamps more closely with the treatment assignments affecting them.

Under acceptance-time attribution, $Y_u$ may still depend on subsequent assignments $W_t$ for $t>u$, as illustrated in Example~\ref{ex:delayed-batching}.
The backward horizon $\ell$ in \eqref{eq:code-return} captures these delayed effects, whereas the forward horizon $k$ captures downstream effects through the marketplace state dynamics.
We use a truncation window of $[-15,+25)$ minutes, corresponding to $(k,\ell)=(4,3)$ under the five-minute assignment cadence.
This choice is guided by the empirical bias--variance diagnostics in Section~\ref{sec:diagnostics}.

\paragraph*{Reporting treatment effects}
We report treatment effects as percentages relative to the estimated control outcome level.
For production switchbacks, the control level is estimated directly from the regression readout.
For quickback experiments, we instead use the first-order approximation
$$
    J(0)\approx J(1/2)-\frac12 J'(1/2).
$$
Replacing $J(1/2)$ with the observed average $\bar Y=T^{-1}\sum_{u=1}^T Y_u$ and $J'(1/2)$ with the ATPG estimator $\widehat\tau_f$ yields
$$
    \widehat J(0):=\bar Y-\frac12\widehat\tau_f.
$$
We then normalize the treatment-effect estimate from each design by its corresponding estimated control level.

\begin{figure}[!tp]
    \centering
    \includegraphics[width=\linewidth]{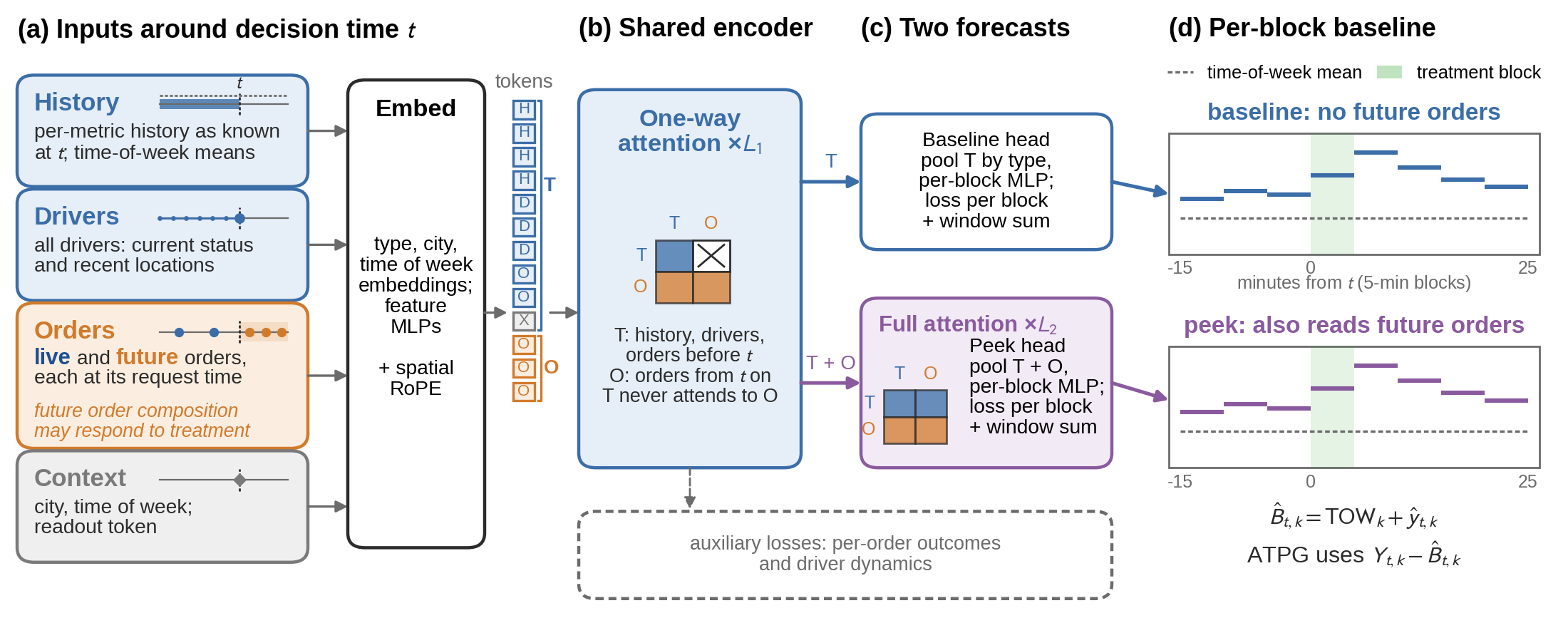}
    \caption{Transformer baseline architecture. A shared backbone processes all driver and order tokens and feeds two heads. The baseline head sees only pre-assignment information and is used to construct the predictive baselines for the reported ATPG estimates. The second head also sees future orders for additional supervision.}
    \label{fig:baseline_architecture}
\end{figure}

\subsection{Return Prediction and Augmentation}

Recall that the observed marketplace components $X_t$ need not constitute a Markov state.
The observed pre-assignment history may therefore contain additional information about the underlying marketplace conditions that is useful for predicting truncated returns.
This motivates the use of flexible prediction models to construct predictive baselines.

To construct the baseline $f_t$ in \eqref{eq:ATPG}, we train a marketplace transformer on pre-experiment data at the quickback assignment cadence, using custom training infrastructure for variable-length city-scale sequences (Figure~\ref{fig:baseline_architecture}).
The model is shared across cities and represents the observed marketplace state components $X_t$ through tokens corresponding to orders and drivers.\footnote{The model uses operational marketplace data (such as driver and order locations and statuses) from Uber's standard data warehouse, subject to its retention policies. All reported results are aggregates.}
Its backbone uses two-dimensional rotary position embeddings (RoPE) based on local coordinates relative to each city center.
An MLP baseline head predicts marketplace metrics, with auxiliary objectives for per-order outcomes and driver dynamics.
One-way attention ensures that information from future orders does not enter the baseline predictions.

For each interval $t$, we use these predictions to construct the baseline $f_t$ for the two-sided truncated return $G_t$.
The baseline is constructed using pre-experiment training data and observed information available before assignment $W_t$, making it measurable with respect to $\mathcal I_t$.
Conditional randomization is preserved by the experimental design, as required by Assumption~\ref{ass:code-adjustment}.
We then compute the ATPG estimator $\widehat\tau_f$ by residualizing $G_t$ against $f_t$.
For comparison, we also consider a time-of-week baseline constructed from historical weekly averages of each metric.

\begin{figure}[!tp]
    \centering
    \includegraphics[width=\linewidth]{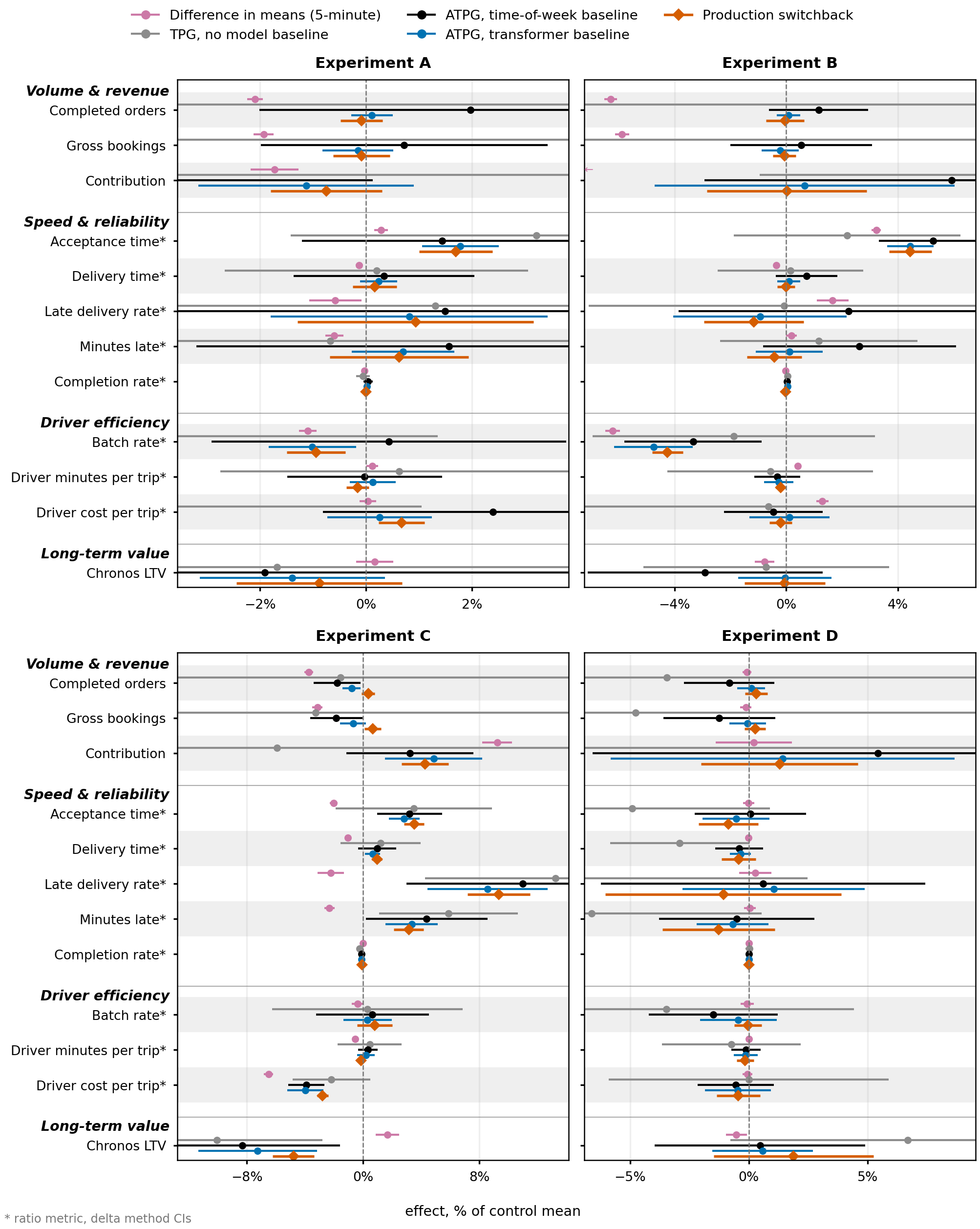}
    \caption{Treatment-effect estimates and confidence intervals for different estimators, including the Chronos long-term value composite (see \citealp{qiu2026reliability}). The ATPG estimator uses a truncation window of $[-15,+25)$ minutes.}
    \label{fig:ATPG-cis}
\end{figure}

\subsection{Comparison with Production Switchbacks}

For comparison, we selected four production switchback experiments at Uber Eats that were used to evaluate candidate production interventions.
Each switchback was followed by a quickback experiment with the same intervention and cities, with both experiments running for a matched two-week duration.

The production switchbacks alternate treatment and control over multi-hour blocks.
Treatment effects are estimated by regressing each metric on the treatment indicator using city-level observations aggregated over periods shorter than the switching interval, with additional controls such as time-of-week.
For ratio metrics, observations are weighted by their denominators to approximate effects on ratios of totals.
Standard errors are computed using Newey--West estimators with bandwidths shorter than the switching interval.
We note that the deterministic alternation in these production switchbacks may yield optimistic confidence intervals relative to randomized switchback designs.

Quickback experiments independently randomize treatment every five minutes with $p=1/2$.
We compute the ATPG estimator $\widehat\tau_f$ using the selected truncation horizons $(k,\ell)=(4,3)$.
Standard errors are computed using the uncentered Newey--West estimator $\widehat V(0)$ with Bartlett weights and bandwidth $H=k+\ell+3=10$, separately for each city.
This bandwidth covers the lags over which adjacent truncated returns overlap, allowing for two additional assignment intervals.
For ratio metrics, we use delta-method linearization.

Figure~\ref{fig:ATPG-cis} compares the treatment-effect estimates and confidence intervals across the two experimental designs and alternative estimators.

\subsection{Empirical Results}

The quickback ATPG estimates are generally consistent with those from production switchbacks: the 95\% confidence intervals overlap in 47 of the 48 metric--intervention pairs (Figure~\ref{fig:ATPG-cis}).
Table~\ref{tab:significance} summarizes agreement with production switchbacks in terms of confidence interval overlap, statistical significance, and the direction of significant effects.
In contrast, the five-minute difference-in-means estimator, which also uses predictive augmentation but does not account for carryover effects, often disagrees with the production switchback estimates.

ATPG confidence intervals are narrower than those of the unaugmented TPG estimator by a median factor of 5.3 across the 48 metric--intervention pairs.
The marketplace transformer further narrows the confidence intervals by a median factor of 2.2 relative to the time-of-week baseline, despite the strong weekly seasonality of Uber metrics.

\begin{table}[!tp]
    \centering
    \caption{Concordance with production switchbacks across 48 matched metric--intervention pairs.}
    \label{tab:significance}
    \begin{tabular}{@{}lrr@{}}
        \toprule
        Result & ATPG & \shortstack[r]{Difference-in-means\\(5-minute)} \\
        \midrule
        95\% confidence intervals overlap & 47 & 26 \\
        95\% confidence intervals do not overlap & 1 & 22 \\
        \midrule
        Significant under both, same direction & 12 & 6 \\
        Significant under quickback estimator only & 1 & 20 \\
        Significant under production switchback only & 3 & 2 \\
        Neither & 32 & 13 \\
        Significant under both, opposing directions & 0 & 7 \\
        \bottomrule
    \end{tabular}
\end{table}

\subsection{Diagnostics}
\label{sec:diagnostics}

\begin{figure}[!tp]
    \centering
    \includegraphics[width=\linewidth]{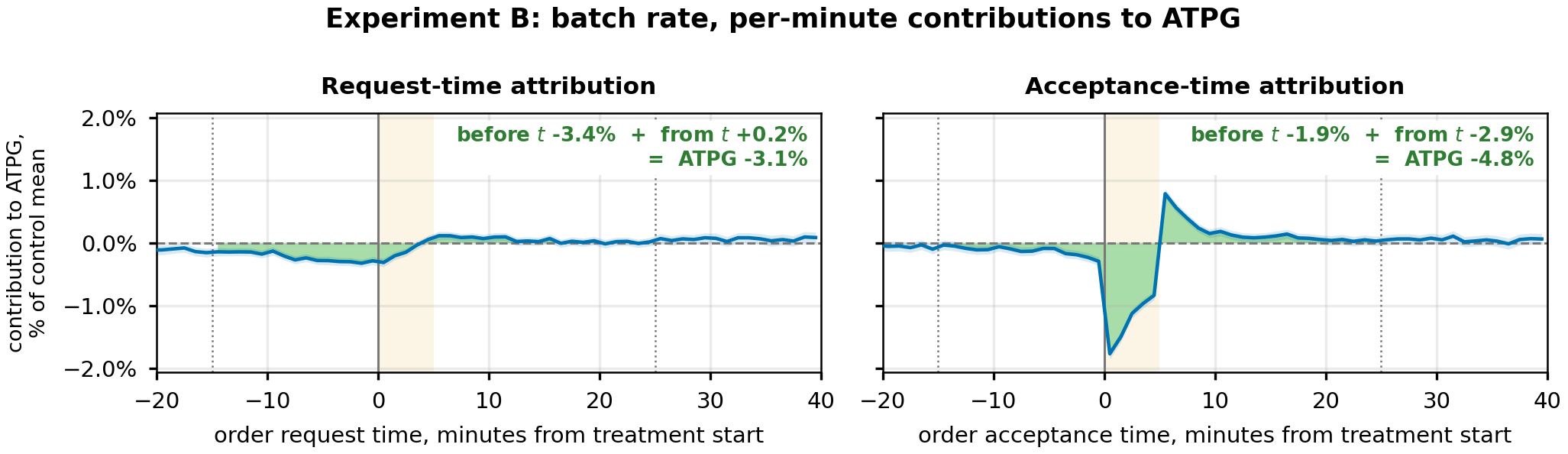}
    \caption{Comparison of batch-rate outcome attribution by acceptance time and request time. Acceptance-time attribution concentrates the estimated treatment effects within a shorter window, allowing a more favorable bias--variance trade-off under truncation. The \emph{before} quantity captures the ATPG estimate of the treatment effect on orders timestamped before the treatment assignment (left of the vertical axis), whereas the \emph{from} quantity captures the estimated treatment effect on orders timestamped at or after the assignment (right of the vertical axis). These two components sum to the ATPG estimate.}
    \label{fig:time_attribution_comparison}
\end{figure}

\begin{figure}[!tp]
    \centering
    \includegraphics[width=.95\linewidth]{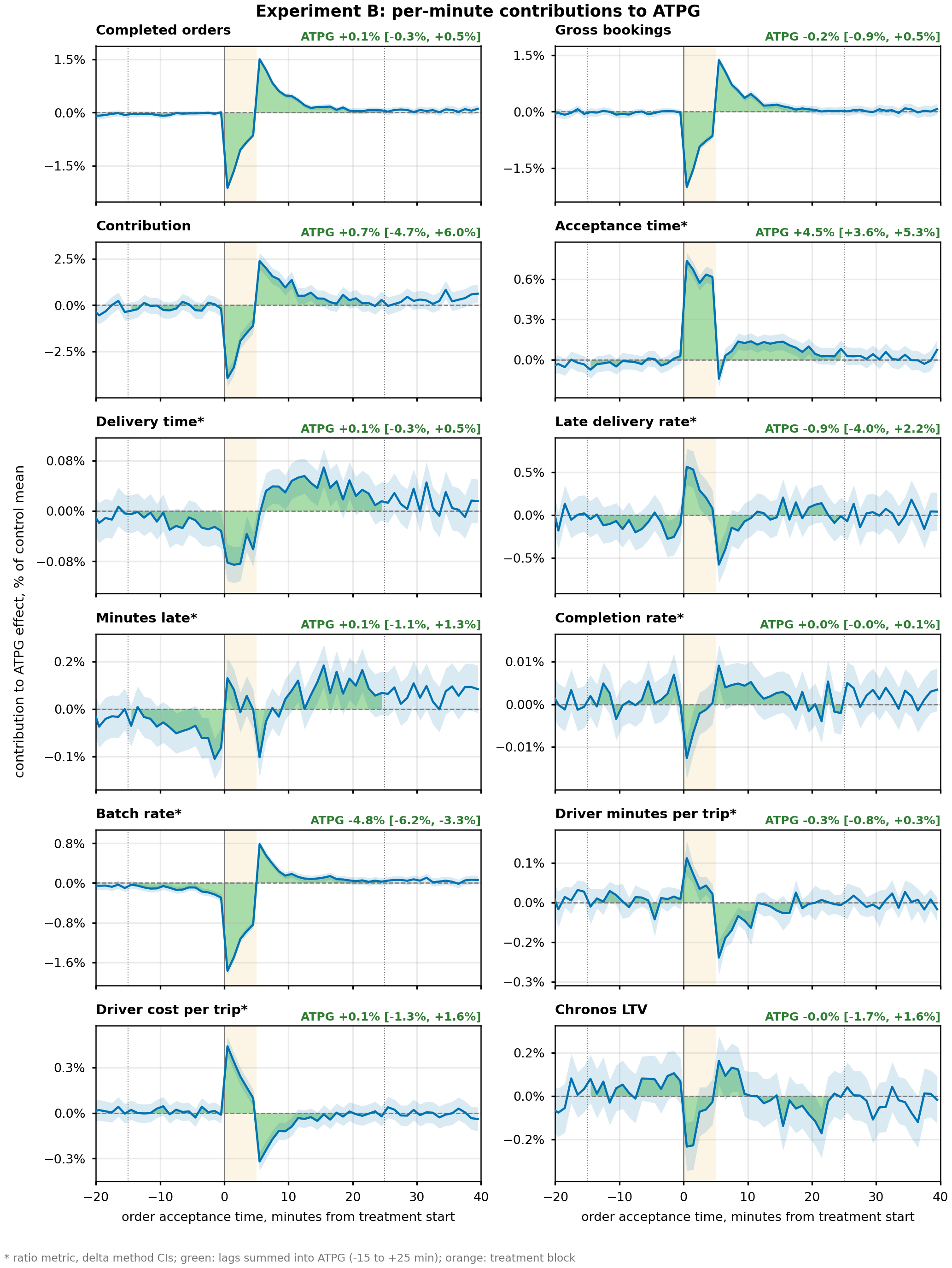}
    \caption{Per-minute contributions to the ATPG estimate for Experiment B. The sum of the contributions within the shaded truncation window equals the ATPG point estimate.}
    \label{fig:lag_decomposition_panel}
\end{figure}

\paragraph*{Truncation diagnostics}
To guide the choice of truncation horizons $(k,\ell)$, we decompose the ATPG estimate $\widehat\tau_f$ into contributions by time lag relative to each treatment assignment (see Appendix~\ref{app:truncation-diagnostics} for details).
By construction, these contributions sum to $\widehat\tau_f$ within the selected window.
Each contribution estimates the average contribution to the policy gradient from outcomes attributed to a given minute relative to the treatment assignment.
Figure~\ref{fig:lag_decomposition_panel} shows that the estimated contributions generally decay beyond $[-15,+25)$ minutes, whereas the variance bound in Theorem~\ref{thm:code-variance} increases with the truncation horizons.
These observations motivate our choice of truncation window.
Figure~\ref{fig:time_attribution_comparison} further compares outcome attribution by acceptance time and request time.
Acceptance-time attribution concentrates the estimated effects within the selected window, whereas request-time attribution produces a more diffuse response extending beyond the truncation boundaries.
In both figures, the highlighted area represents the contributions retained in the ATPG estimate.

\paragraph*{Coverage diagnostics}
To assess statistical calibration, we conduct Monte Carlo simulations by re-randomizing treatment assignments under a null treatment effect.
The resulting 95\% ATPG confidence intervals achieve approximately nominal coverage, with an empirical coverage rate of 95.2\% over 200 re-randomizations.

\section{Discussion}

In this paper, we study quickback experiments as an alternative to conventional switchback experiments for evaluating marketplace interventions.
Rather than waiting for the marketplace to stabilize under each treatment assignment, quickback experiments use rapid randomization and account for temporal interference at the estimation stage.
Our empirical evaluation at Uber shows that quickback experiments analyzed with the ATPG estimator can achieve estimation performance comparable to production switchbacks and lead to similar operational decisions.

ATPG uses predictions of truncated returns as control variates to improve estimation precision.
In our application at Uber, we use two-sided truncation to capture both carryover effects on subsequent outcomes and the effects of later treatment assignments on unresolved outcomes attributed to earlier intervals.
Our analysis characterizes how the truncation horizons enter the bias and variance bounds.

We further show that the variance reduction from predictive augmentation depends not only on prediction accuracy but also on the temporal covariance structure of the estimator.
Under conditional randomization, predictive augmentation introduces no additional bias, regardless of prediction accuracy.

For statistical inference, we establish a central limit theorem for the ATPG estimator and provide conditions for consistent variance estimation using the Newey--West estimator.
Of particular practical interest is the uncentered version of the variance estimator, which yields asymptotically conservative confidence intervals for the truncated-gradient target without the need to estimate time-varying score means.
This is particularly useful in nonstationary marketplaces, where accurately estimating these means from a single trajectory can be difficult.
Extending these coverage guarantees to the GATE additionally requires controlling the approximation bias.

Taken together, our results suggest that experimental design and estimation should be considered jointly.
Rapid randomization offers greater flexibility in running marketplace experiments and spreads each intervention more evenly across participants, while the ATPG estimator accounts for temporal interference without requiring a fully specified model of the marketplace dynamics.
Extending our empirical evaluation to a broader range of interventions and developing predictive augmentation methods that explicitly account for temporal covariance are promising directions for future work.

\clearpage
\section*{Acknowledgments}
We are especially grateful to Mehul Parsana for developing an initial version of a marketplace representation model, to Peter Toth for experimentation science support and early work exploring estimation approaches for this problem, and to Gilad Turok for early work comparing estimation methods during his internship.
We thank the Uber experimentation team, including Alejandro Lagomarsino and Chenyu Qiu, for support and helpful discussions, as well as the Michelangelo team for platform support.
We also thank Jason Weitze, Will Grimme, and Ludovica Rizzo for helpful discussions, and the Uber product teams supporting our quickback experiments.
Finally, we thank Tianyi Peng for his contributions to the development of the original truncated policy gradient estimator, which laid the foundation for this work.

\section*{Statement on AI use}
OpenAI Codex and Anthropic Claude Code assisted with software development, analysis, figures, and proofreading.

\phantomsection
\addcontentsline{toc}{section}{References}
\begingroup
\small
\setlength{\bibsep}{2pt plus 0.5pt minus 0.5pt}
\bibliographystyle{abbrvnat}
\bibliography{references}
\endgroup

\clearpage
\appendix
\numberwithin{equation}{section}
\numberwithin{theorem}{section}
\numberwithin{assumption}{section}
\startcontents[appendices]
\pdfbookmark[1]{Appendices}{appendices}
\section*{Appendices}
\printcontents[appendices]{}{1}[3]{}

\section{Technical proofs}
\label{app:code-theory}

This appendix collects the proofs of the main theoretical results.
We first establish the score and augmentation identities, then prove the bias and variance bounds, the variance-reduction results, and the statistical inference results.
Supplementary examples, implementation conditions, and the extension to learned predictors are collected in Appendix~\ref{app:code-supplement}.
Unless otherwise stated, we work under Assumption~\ref{ass:code-adjustment}, and all expectations and variances are taken under the experimental policy $p=1/2$.
We define total variation distance as half the $\ell_1$ distance.

\subsection{Score identities and predictive augmentation}
\label{app:code-score}

We first establish the score identities and augmentation properties used in the proofs below.

Conditional on the assignment sequence $W_{1:T}$, the joint distribution of the outcomes $Y_{1:T}$ does not depend on the randomization probability $p$.
Thus, the dependence of the joint likelihood on $p$ comes entirely from the assignment mechanism.
Under independent Bernoulli$(p)$ randomization, the derivative of the log likelihood is
\[
\sum_{t=1}^T\left\{\frac{W_t}{p}-\frac{1-W_t}{1-p}\right\},
\]
which equals $\sum_{t=1}^T Z_t$ at $p=1/2$.
Applying the likelihood-ratio identity gives
$$
 J'(1/2)=\frac1T\sum_{t=1}^T\sum_{u=1}^T\E[Z_tY_u].
$$
The same argument applies when only a subset of assignment probabilities varies, in which case the derivative involves only the scores from those periods.

Under Assumption~\ref{ass:code-adjustment}, $f_t$ is measurable with respect to $\mathcal I_t$ and $\E[Z_t\mid\mathcal I_t]=0$.
It follows that $\E[Z_tf_t]=0$.
Moreover, for $s<t$, the increasing information sets imply that $Z_sf_sf_t$ is measurable with respect to $\mathcal I_t$.
Hence,
\[
 \E[Z_sf_sZ_tf_t]
 =\E[Z_sf_sf_t\E[Z_t\mid\mathcal I_t]]
 =0.
\]
Since $Z_t^2=4$, we obtain
\begin{equation}
 \E[T^{-1}\sum_{t=1}^T Z_tf_t]=0,\qquad
 \Var(T^{-1}\sum_{t=1}^T Z_tf_t)=\frac4{T^2}\sum_{t=1}^T\E[f_t^2].
 \label{eq:code-control-variance}
\end{equation}
Thus, the augmented estimator $\widehat\tau_f=\widehat\tau_0-T^{-1}\sum_{t=1}^T Z_tf_t$ has the same expectation as the unaugmented estimator.
Expanding the truncated return and rearranging the summation gives
\begin{equation}
 \E[\widehat\tau_f]=\E[\widehat\tau_0]
 =\frac1T\sum_{u=1}^T
 \sum_{t=\max\{1,u-k\}}^{\min\{T,u+\ell\}}\E[Z_tY_u].
 \label{eq:code-truncated-target}
\end{equation}

\subsection{Bias bound}
\label{app:code-bias}

Define $\Psi_k(\gamma)=\sum_{j=0}^{k-2}(j+1)\gamma^j$, with empty sums zero.
Under the conditions of Theorem~\ref{thm:code-gate-bias}, the explicit bound is
\begin{equation}
\begin{split}
 |\E[\widehat\tau_f]-\tau|
 &\le 2M\delta^2\Psi_k(\gamma)
 +\frac{2M\delta\gamma^k}{1-\gamma}+2M(D-\ell)_+\\
 &\quad +\frac{M\delta(1-\gamma^k)}{1-\gamma}\min\{D(D+1),4\}\\
 &\quad +M\min\!\left\{\frac{D(D^2-1)}3,\;2\bigl(1+\sqrt{D+1}\bigr)\right\}.
\end{split}
 \label{eq:code-gate-bias-explicit}
\end{equation}

\subsubsection{Proof of Theorem~\ref{thm:code-gate-bias}}
\label{app:code-gate-bias-proof}
\emph{Backward truncation.}
For each outcome $u$, put $a=\max\{1,u-k\}$ and $v=\min\{u+D,T\}$.
Consider the hypothetical policy with treatment probability $p$ on $a,\ldots,v$ and probability $1/2$ elsewhere.
Let $\nu_p$ be its law of $S_u$, and let $g_p(s)$ be the expected final outcome $Y_u$ when this process starts at $S_u=s$.
Only assignments $u,\ldots,v$ and states $u,\ldots,u+D$ enter this expectation.
Write $L_u(p)=\nu_pg_p$ for the hypothetical policy's expected outcome, where distributions act on functions by integration.
The score identity gives
\[
 L'_u(1/2)=\sum_{t=a}^{v}\E[Z_tY_u],
 \qquad \E[Z_tY_u]=0\quad(t>v).
\]
Comparing with~\eqref{eq:code-truncated-target}, only terms with $u+\ell<t\le v$ can be missing.
Each has absolute value at most $2M$, so
\begin{equation}
 \left|\E[\widehat\tau_f]-\frac1T\sum_{u=1}^T L'_u(1/2)\right|
 \le\frac{2M}{T}\sum_{u=1}^T(\min\{D,T-u\}-\ell)_+
 \le2M(D-\ell)_+.
 \label{eq:code-window-tail}
\end{equation}

\paragraph*{Policy expansion}
Write $P_p^t=(1-p)P_0^t+pP_1^t$.
Differentiating the product $P_p^a\cdots P_p^{u-1}$ and expanding about $p=1/2$ at either endpoint $z\in\{0,1\}$ gives
\begin{align*}
 \nu_z=\nu_{1/2}+(z-\tfrac12)\nu'_{1/2}+R_z, \qquad
 \|\nu'_{1/2}\|_1\le\frac{2\delta(1-\gamma^k)}{1-\gamma},
 \qquad \|R_z\|_1 \le\delta^2\Psi_k(\gamma).
\end{align*}
For the derivative bound, each insertion $P_1^t-P_0^t$ has row $\ell_1$ norm at most $2\delta$ and zero row sum, and subsequent kernels contract by $\gamma$.
For the remainder, telescope the endpoint product around the mixed product and telescope each resulting prefix once more.
Each pair of insertions has row norm at most $\delta$ per insertion, yielding
\[
 \|R_z\|_1
 \le\delta^2\sum_{a\le i<j<u}\gamma^{u-i-2}
 \le\delta^2\Psi_k(\gamma).
\]

\paragraph*{Delayed-outcome response}
Let $\E_{u,s}$ denote expectation for the experimental process started at $S_u=s$.
The score identity and Cauchy--Schwarz give
\begin{align*}
 |g'_{1/2}(s)|
 &=\left|\E_{u,s}\!\left[Y_u\sum_{t=u}^{v}Z_t\right]\right|\\
 &\le M\left(\E_{u,s}\!\left[\left(\sum_{t=u}^{v}Z_t\right)^2\right]\right)^{1/2}
 =2M\sqrt{v-u+1}\le2M\sqrt{D+1}.
\end{align*}
Since $\|g_p\|_\infty\le M$, this bounds the endpoint contrast minus the midpoint derivative by $2M(1+\sqrt{D+1})$, and the endpoint average minus the midpoint value by $2M$.
For each state, $g_p$ is also a Bernstein polynomial based on at most $D+1$ Bernoulli samples, with coefficients in $[-M,M]$.
Bounded finite differences give second- and third-derivative bounds $4MD(D+1)$ and $8M(D+1)D(D-1)$.
Combining Taylor's theorem with the preceding bounds yields
\begin{align*}
 \|g_1-g_0-g'_{1/2}\|_\infty
 &\le M\min\!\left\{\frac{D(D^2-1)}3,\;2\bigl(1+\sqrt{D+1}\bigr)\right\},\\
 \left\|\frac{g_1+g_0}{2}-g_{1/2}\right\|_\infty
 &\le M\min\!\left\{\frac{D(D+1)}2,\;2\right\}.
\end{align*}
The two Taylor constants are $1/24$ and $1/8$.
Substitute these bounds into
\begin{align*}
 L_u(1)-L_u(0)-L'_u(1/2)
 &=\nu_{1/2}(g_1-g_0-g'_{1/2})\\
 &\quad+\nu'_{1/2}\left(\frac{g_1+g_0}{2}-g_{1/2}\right)+R_1g_1-R_0g_0.
\end{align*}
This bounds the local policy approximation by the first, fourth, and fifth terms of~\eqref{eq:code-gate-bias-explicit}.

\paragraph*{Global comparison}
If $a=1$, the hypothetical and global (e.g., total treatment or control) endpoints have the same expected outcome.
Otherwise, telescoping the transitions before $a$ bounds the $\ell_1$ difference between their laws of $S_a$ by $\delta(1-\gamma^{a-1})/(1-\gamma)$.
The next $k$ common transitions contract this difference by $\gamma^k$.
Since $|g_z|\le M$,
\[
 |\E_z[Y_u]-L_u(z)|\le\frac{M\delta\gamma^k}{1-\gamma},
 \qquad z\in\{0,1\}.
\]
Averaging over $u$ and adding the backward-truncation bound~\eqref{eq:code-window-tail} proves~\eqref{eq:code-gate-bias-explicit}.
Finally, $(1-\gamma)^2\Psi_k(\gamma)=1-\gamma^k-k(1-\gamma)\gamma^{k-1}\le 1-\gamma^k$, $1-\gamma^k\le1$, and, for integer $D\ge0$,
\[
 \begin{aligned}
 \min\{D(D+1),4\}&\le4\min\{D,1\},\\
 \min\!\left\{\frac{D(D^2-1)}3,\;2\bigl(1+\sqrt{D+1}\bigr)\right\}
 &\le6\sqrt{(D-1)_+},
 \end{aligned}
\]
give the main order bound with universal constant $6$.\qed

The finite-horizon sum in~\eqref{eq:code-window-tail} can replace $2M(D-\ell)_+$ in~\eqref{eq:code-gate-bias-explicit} and vanishes when $\ell\ge D$.

\subsection{Variance bound}
\label{app:code-variance-bound}

For this proof, write $q=k+\ell+1$ and $b=k+\max\{\ell,D\}$.
Under the conditions of Theorem~\ref{thm:code-variance}, the explicit bound is
\begin{equation}
 \sqrt{\Var(\widehat\tau_f)}
 \le2M\sqrt{\frac qT\left(2q+1+2(D-\ell)_++\frac{4\gamma}{1-\gamma}\right)}
 +\frac2T\left(\sum_{t=1}^T\E[f_t^2]\right)^{1/2}.
 \label{eq:code-variance-bound-explicit}
\end{equation}

\subsubsection{Proof of Theorem~\ref{thm:code-variance}}
\label{app:code-variance-proof}
\emph{Outcome contributions.}
Reindex the estimator as
\[
 T\widehat\tau_0=\sum_{u=1}^T B_u,\qquad
 B_u=Y_u\sum_{t=a_u}^{\min\{T,u+\ell\}}Z_t,\qquad
 a_u=\max\{1,u-k\}.
\]
Let $\E_{a_u,s}$ denote expectation when the experimental process starts at $S_{a_u}=s$.
Bounded outcomes and independent centered scores give, uniformly in $s$,
\[
 \E_{a_u,s}[B_u^2]
 \le M^2\E_{a_u,s}\!\left[
       \left(\sum_{t=a_u}^{\min\{T,u+\ell\}}Z_t\right)^2\right]
 \le V,\qquad V=4M^2q.
\]
Thus $\Var(B_u)\le V$.
Define
\[
 \bar B_u=\left(\sum_{t=a_u}^{\min\{T,u+\ell\}}Z_t\right)
          \E[Y_u\mid S_{1:T+D},W_{1:T}].
\]
Conditional independence of the outcomes gives
$\operatorname{Cov}(B_i,B_j)=\operatorname{Cov}(\bar B_i,\bar B_j)$ for $i\ne j$.
Conditional Jensen's inequality gives $\E_{a_u,s}[\bar B_u^2]\le V$, so the restart mean $g_u(s)=\E_{a_u,s}[\bar B_u]$ satisfies $\|g_u\|_\infty\le\sqrt V$.

\paragraph*{Temporal covariance}
For $j-i\ge b+2$, put $e=i+\max\{\ell,D\}$.
Then $a_j\ge e+2$ and $e\le T-2$.
The local variable $\bar B_i$ is measurable with respect to $\mathcal G_e:=\sigma(S_{1:e+1},W_{1:e})$.
Propagating $g_j$ from $S_{e+1}$ through $a_j-e-1=j-i-b-1$ contracting kernels gives
\[
 \left|\E[\bar B_j\mid\mathcal G_e]-\E\bar B_j\right|
 \le2\sqrt V\,\gamma^{j-i-b-1}.
\]
Together with $\E|\bar B_i-\E\bar B_i|\le\sqrt V$, this implies
\[
 |\operatorname{Cov}(B_i,B_j)|
 \le2V\gamma^{j-i-b-1},\qquad j-i\ge b+2.
\]
For nearer pairs, Cauchy--Schwarz gives $|\operatorname{Cov}(B_i,B_j)|\le V$.
Summing the diagonal, the first $b+1$ lags, and the remaining geometric tail yields
\begin{equation}
 \Var(\widehat\tau_0)
 \le\frac{4M^2q}{T}\left(2b+3+\frac{4\gamma}{1-\gamma}\right).
 \label{eq:code-unadjusted-variance}
\end{equation}

\paragraph*{Predictive augmentation}
Using $\widehat\tau_f=\widehat\tau_0-T^{-1}\sum_tZ_tf_t$, the triangle inequality in $L^2$ and~\eqref{eq:code-control-variance} give~\eqref{eq:code-variance-bound-explicit}, since $b=q-1+(D-\ell)_+$.
Under the theorem's additional condition $|f_t|\le Mq$, the control has standard deviation at most $2Mq/\sqrt T$.
Since $q\le b+1\le b+(1-\gamma)^{-1}$ and
\[
 2b+3+\frac{4\gamma}{1-\gamma}
 \le4\left[b+\frac1{1-\gamma}\right],
\]
the standard deviation of $\widehat\tau_f$ is at most $6M\sqrt{q[b+(1-\gamma)^{-1}]/T}$.
Hence
\[
 \Var(\widehat\tau_f)
 \le\frac{36M^2q}{T}\left[b+\frac1{1-\gamma}\right],
\]
which proves~\eqref{eq:code-variance-bound}.\qed

\subsection{Variance reduction and optimal augmentation}
\label{app:code-variance}

We first derive the exact variance reduction from predictive augmentation and then characterize the variance-optimal predictor.
Both arguments use the orthogonality of the augmentation terms established in Appendix~\ref{app:code-score}.

\subsubsection{Proof of Theorem~\ref{thm:code-variance-reduction}}
\label{app:code-variance-reduction-proof}
By $\widehat\tau_f=\widehat\tau_0-T^{-1}\sum_tZ_tf_t$ and~\eqref{eq:code-control-variance},
\[
 \Var(\widehat\tau_0)-\Var(\widehat\tau_f)
 =\frac2{T^2}\sum_{s,t=1}^T
       \operatorname{Cov}(Z_sG_s,Z_tf_t)
  -\frac4{T^2}\sum_{t=1}^T\E[f_t^2].
\]
For $s=t$, the covariance is $4\E[G_tf_t]$, since $Z_t^2=4$ and $\E[Z_tf_t]=0$.
Combining the diagonal terms with the last sum gives
\[
 \frac4{T^2}\sum_t\{2\E[G_tf_t]-\E[f_t^2]\}
 =\frac4{T^2}\sum_t\{\E[G_t^2]-\E[(G_t-f_t)^2]\}.
\]
The remaining terms are exactly the cross-time covariance term in~\eqref{eq:code-control-gain}.\qed

\subsubsection{Proof of Proposition~\ref{prop:code-optimal-baseline}}
\label{app:code-optimal-baseline-proof}
Denote $A=\sum_tZ_tG_t$.
Since $A$ is square-integrable, so is each $f_t^\ast$.
By~\eqref{eq:code-control-variance} and conditional expectation,
\begin{align*}
 T^2\Var(\widehat\tau_f)
 &=\Var(A)+4\sum_t\E[f_t^2]-2\sum_t\E[AZ_tf_t]\\
 &=\Var(A)-4\sum_t\E[(f_t^\ast)^2]
   +4\sum_t\E[(f_t-f_t^\ast)^2].
\end{align*}
Taking $f=f^\ast$ proves~\eqref{eq:code-optimal-baseline-variance} and uniqueness.
Equivalently, $\sum_tZ_tf_t^\ast$ is the $L^2$ projection of $A-\E[A]$ onto the space of controls $\sum_tZ_th_t$ with $h_t\in L^2(\mathcal I_t)$: the controls from different times are orthogonal, and the residual is orthogonal to every admissible control.
Expanding $A$ in~\eqref{eq:code-optimal-baseline} and using $Z_t^2=4$ gives~\eqref{eq:code-optimal-baseline-decomposition}.\qed

\paragraph*{Mean-squared error}
Because augmentation preserves the expectation, the same variance gain equals the reduction in GATE mean-squared error.
More generally,
\[
 \E[(\widehat\tau_f-\tau)^2]
 =\Var(\widehat\tau_f)+(\E[\widehat\tau_f]-\tau)^2.
\]
Adding the squared right-hand sides of~\eqref{eq:code-gate-bias-explicit} and~\eqref{eq:code-variance-bound-explicit} therefore gives an explicit GATE mean-squared-error bound.

\subsection{Statistical inference}
\label{app:code-inference}

We first state the supporting lemmas, then prove the regularity result for finite-memory predictors and the lemmas used for asymptotic normality and variance estimation.
We then give a complete proof of Theorem~\ref{thm:code-inference}, followed by the proof of Proposition~\ref{prop:code-nw-uncentered}.
Bandwidth and centering choices, learned predictors, and further properties of the uncentered estimator are discussed in Appendix~\ref{app:code-supplement}.

Throughout, $k$, $\ell$, and $D$ are fixed as $T\to\infty$.
We allow a triangular array and suppress $T$ in the time-indexed variables.
Write
\[
 \theta_T=\E[\widehat\tau_f]=\E[\widehat\tau_0],\qquad
 \varepsilon_t=\psi_t-\mu_t,\qquad
 V_T=\Var(\widehat\tau_f).
\]
Constants denoted by $C$ may change from line to line but do not depend on $T$ or the time indices.
Expectations and variances are taken under the experimental sampling law, including any predictable fitting of the baseline.
For a predictor trained on independent data, the results may instead be interpreted conditionally on those data, provided all stated assumptions hold for the conditional law.
In that interpretation, $V_T$ is the conditional sampling variance.

All coverage statements concern the truncated-gradient target $\theta_T$.
A sufficient condition for the respective exact or conservative asymptotic coverage guarantees to extend to the GATE is
\begin{equation}
 \frac{|\theta_T-\tau|}{\sqrt{V_T}}\longrightarrow0.
 \label{eq:code-gate-inference}
\end{equation}
Theorem~\ref{thm:code-gate-bias} bounds this approximation bias but does not imply~\eqref{eq:code-gate-inference} for fixed truncation horizons.

\paragraph*{Supporting lemmas}
\label{app:code-inference-lemmas}

The following lemmas control score covariances, the oracle variance estimator, and the effect of replacing the true score means by estimates.

Let $K_T$ be the Bartlett matrix,
\[
 (K_T)_{s,t}=\left(1-\frac{|t-s|}{H_T}\right)_+,
 \qquad 1\le s,t\le T,
\]
and write $\varepsilon=(\varepsilon_1,\ldots,\varepsilon_T)^\top$.
The oracle estimator is $\widetilde V=T^{-2}\varepsilon^\top K_T\varepsilon$.

\begin{lemma}[Covariance and lag-product bounds]
\label{lem:code-score-products}
Under the boundedness and mixing requirements of Assumption~\ref{ass:code-inference}, there is a constant $C$ such that
\begin{equation}
\begin{split}
 |\Cov(\varepsilon_s,\varepsilon_t)|&\le C\gamma_\alpha^{|t-s|}\quad(s\ne t),\\
 \sup_{0\le h<T}\Var\!\left(\frac1T\sum_{t=1}^{T-h}\varepsilon_t\varepsilon_{t+h}\right)&\le\frac CT.
\end{split}
 \label{eq:code-lag-product-bound}
\end{equation}
Also, $\Var(\sum_{t\in I}\varepsilon_t)\le C|I|$ for every deterministic index set $I\subseteq[T]$.
In particular, $TV_T\le C$.
\end{lemma}

\begin{lemma}[Oracle Newey--West bound]
\label{lem:code-nw-oracle}
Under Assumption~\ref{ass:code-inference}, for $1\le H_T\le T$,
\begin{equation}
 T(\widetilde V-V_T)=O_p\!\left(\frac1{H_T}+\frac{H_T}{\sqrt T}\right).
 \label{eq:code-nw-oracle}
\end{equation}
\end{lemma}

\begin{lemma}[Estimated centering]
\label{lem:code-nw-centering}
Let $R_T=T^{-1}\sum_t(\widehat\mu_t-\mu_t)^2$.
For every realization,
\begin{equation}
 \bigl|T\{\widehat V(\widehat\mu)-\widetilde V\}\bigr|\le2\sqrt{T\widetilde V\,H_TR_T}+H_TR_T.
 \label{eq:code-centering-bound}
\end{equation}
\end{lemma}

\subsubsection{Proof of Proposition~\ref{prop:code-score-mixing}}
\label{app:code-score-regularity}
Under the quickback design, the full state $S_t$ evolves according to the mixed transition kernel $P_{1/2}^t=(P_0^t+P_1^t)/2$, which has contraction coefficient at most $\gamma$ by Assumption~\ref{ass:code-state}.
Thus, after $h$ transitions, the full-state distributions starting from any two initial distributions differ in total variation by at most $\gamma^h$.
Since generating subsequent states and assignments from a common transition law cannot increase this distance, the strong mixing coefficient between state--assignment blocks separated by $h$ periods is bounded by $\gamma^{h-1}$.

By the conditional independence of the outcomes given the full state and assignment trajectories, we can represent each outcome as
\[
    Y_u=F_{u,T}\!\left(S_{u:u+D},W_{u:\min\{u+D,T\}},\xi_u\right),
\]
where the $\xi_u$ are independent uniform random variables that are also independent of the full state--assignment trajectory.
This representation follows from the conditional outcome law and requires no additional independence assumption.

Since $X_t$ is a component of $S_t$, the predictor $f_t$ is also a function of the corresponding window of full states and assignments.
Recall that $\psi_t=Z_t(G_t-f_t)$.
The predictor $f_t$ depends only on the current observation $X_t$ and the observations and assignments from the preceding $r$ periods. Since the return $G_t$ aggregates outcomes from periods $t-\ell$ to $t+k$, each augmented score depends only on full states, assignments, and outcome noises within the time window
\[
    [t-\max\{r,\ell\},\,t+k+D],
\]
with the indices appropriately restricted at the experiment boundaries.
Consequently, two blocks of augmented scores separated by $h$ periods depend on blocks of the underlying process separated by at least $h-\max\{r,\ell\}-k-D$ periods.

Let $L=\max\{r,\ell\}+k+D+1$.
Since the outcome noises are independent and the full state--assignment process is geometrically mixing, we obtain
\[
    \alpha_T(h)\le \gamma^{(h-L)_+}
    \le \gamma^{-L}\gamma^h.
\]
As $r$, $k$, $\ell$, and $D$ are fixed, the constant $\gamma^{-L}$ is independent of $T$, establishing the uniform geometric strong mixing condition in Assumption~\ref{ass:code-inference}.

Finally, since $|Z_t|=2$ and $|Y_u|\le M$, we have
\[
    |\psi_t|
    \le 2(|G_t|+|f_t|)
    \le 2\left\{M(k+\ell+1)+\sup_{t,T}\|g_{t,T}\|_\infty\right\}
    <\infty.
\]
The right-hand side is independent of $t$ and $T$, which establishes uniform boundedness and completes the proof.\qed

\subsubsection{Proof of Lemma~\ref{lem:code-score-products}}
\label{app:code-score-products-proof}
For bounded random variables separated by $h$ periods, the strong-mixing covariance inequality bounds the absolute covariance by $4\alpha_T(h)$ times the product of their supremum norms.
Set $a(0)=1$ and $a(h)=\min\{1,C_\alpha\gamma_\alpha^h\}$ for $h\ge1$.
The individual-score bound follows immediately.
Summing it over $I\times I$ gives $\Var(\sum_{t\in I}\varepsilon_t)\le C|I|$ and hence $TV_T\le C$.

For the lag-product bound, let $R_{t,h}=\varepsilon_t\varepsilon_{t+h}$.
First suppose $h\ge1$ and consider two products whose starting indices differ by $d>0$.
If $d<h$, the four indices are ordered as $t<t+d<t+h<t+d+h$.
Since $\E[\varepsilon_t]=0$, separating the first variable from the other three gives
\[
 \left|\E[\varepsilon_t\varepsilon_{t+h}\varepsilon_{t+d}\varepsilon_{t+d+h}]\right|\le Ca(d).
\]
Each pair expectation is bounded by $Ca(h)$, so
\[
 |\Cov(R_{t,h},R_{t+d,h})|\le C\{a(d)+a(h)^2\}.
\]
If $d>h$, the products are separated by $d-h$ periods, giving the bound $Ca(d-h)$.
At $d=0$ and $d=h$, boundedness gives a constant bound.
Because $\sum_{d\ge1}a(d)<\infty$ and $\sup_h h a(h)^2<\infty$, the absolute covariance row sums of $(R_{t,h})_t$ are uniformly bounded in $h$.
For $h=0$, the same conclusion follows by applying the covariance inequality directly to the squared scores.
Summing the row bounds and dividing by $T^2$ proves the lag-product claim.\qed

\subsubsection{Proof of Lemma~\ref{lem:code-nw-oracle}}
\label{app:code-nw-oracle-proof}
Write $c_{s,t}=\Cov(\psi_s,\psi_t)$.
The covariance bound in Lemma~\ref{lem:code-score-products} yields
\begin{align*}
 T\,|\E[\widetilde V]-V_T|
 &\le\frac1T\sum_{0<|t-s|<H_T}\frac{|t-s|}{H_T}|c_{s,t}|+\frac1T\sum_{|t-s|\ge H_T}|c_{s,t}|\\
 &\le C\left(\frac1{H_T}+\gamma_\alpha^{H_T}\right)\le\frac C{H_T}.
\end{align*}
The two sums account for Bartlett downweighting and the omitted covariance tail.
This calculation does not require stationarity.

For the random error, set $\widetilde\Gamma_h=T^{-1}\sum_{t=1}^{T-h}\varepsilon_t\varepsilon_{t+h}$.
The lag-product bound in Lemma~\ref{lem:code-score-products} and the triangle inequality in $L^2$ give
\begin{align*}
 \|T\{\widetilde V-\E[\widetilde V]\}\|_2
 &\le\|\widetilde\Gamma_0-\E\widetilde\Gamma_0\|_2+2\sum_{h=1}^{H_T-1}\left(1-\frac h{H_T}\right)\|\widetilde\Gamma_h-\E\widetilde\Gamma_h\|_2\\
 &\le C\frac{H_T}{\sqrt T}.
\end{align*}
Combining the bias and random-error bounds proves~\eqref{eq:code-nw-oracle}.\qed

\subsubsection{Proof of Lemma~\ref{lem:code-nw-centering}}
\label{app:code-nw-centering-proof}
For any vector $x$, extended by zero outside $[T]$,
\begin{equation}
 x^\top K_Tx=\frac1{H_T}\sum_{r\in\mathbb Z}\left(\sum_{i=0}^{H_T-1}x_{r-i}\right)^2\ge0.
 \label{eq:code-bartlett-psd}
\end{equation}
Thus $K_T$ is positive semidefinite.
Its absolute row sums are at most $\sum_{|h|<H_T}(1-|h|/H_T)=H_T$, so $\|K_T\|_{\mathrm{op}}\le H_T$.
Write $d_t=\widehat\mu_t-\mu_t$ and set $A_T=T^{-1}d^\top K_Td\le H_TR_T$.
Expanding the quadratic form gives
\[
 T\{\widehat V(\widehat\mu)-\widetilde V\}=A_T-\frac2T\varepsilon^\top K_Td.
\]
Cauchy--Schwarz for the positive-semidefinite form bounds the absolute cross term by $2\sqrt{T\widetilde V\,A_T}$.
Substituting $A_T\le H_TR_T$ proves~\eqref{eq:code-centering-bound}.
The inequality does not require independence between the centering estimates and the scores.\qed

\subsubsection{Proof of Theorem~\ref{thm:code-inference}}
\label{app:code-clt-proof}
\label{app:code-hac-proof}
\emph{Asymptotic normality.}
Let $\sigma_T^2=\Var(\sum_t\varepsilon_t)=T^2V_T$.
By Lemma~\ref{lem:code-score-products} and variance nondegeneracy, $cT\le\sigma_T^2\le CT$ for some $c>0$ and all sufficiently large $T$.

Partition $[T]$ into retained blocks of length $\lfloor T^{1/3}\rfloor$, separated by gaps of length $g_T=\lceil C_0\log T\rceil$.
Choose $C_0$ large enough that $T^2\alpha_T(g_T)\to0$.
The gaps and the final incomplete block contain $O(T^{2/3}\log T+T^{1/3})=o(T)$ indices.
By Lemma~\ref{lem:code-score-products}, the sum over these removed indices has variance $o(T)$ and is therefore negligible relative to $\sigma_T$.

Let $B_1,\ldots,B_{m_T}$ be the centered sums over the retained blocks, and let $B_1^\ast,\ldots,B_{m_T}^\ast$ be independent variables with the same respective marginal distributions.
Applying the mixing inequality successively to the block characteristic functions gives, for each fixed $u\in\mathbb R$,
\[
 \left|\E\exp\!\left(\frac{iu}{\sigma_T}\sum_jB_j\right)-\prod_j\E\exp\!\left(\frac{iuB_j}{\sigma_T}\right)\right|
 \le Cm_T\alpha_T(g_T)\longrightarrow0.
\]
Thus it remains to establish a CLT for the independent block sum.
The total absolute covariance between distinct retained blocks is at most $CT^2\alpha_T(g_T)=o(T)$.
Together with the negligible removed sum and Cauchy--Schwarz, this gives
\[
 \Var\!\left(\sum_jB_j^\ast\right)=\sigma_T^2\{1+o(1)\}.
\]
Uniform boundedness also gives
\[
 \max_j|B_j^\ast|/\sigma_T\le CT^{1/3}/\sqrt T\longrightarrow0,
\]
so the independent triangular-array Lindeberg condition holds.
The resulting normal limit transfers to the retained blocks through the characteristic-function bound.
Restoring the negligible gaps proves~\eqref{eq:code-clt}.
The argument uses the actual variance $V_T$ and does not require $TV_T$ to converge.

\paragraph*{Consistent variance estimation and coverage}
Under~\eqref{eq:code-hac-conditions}, Lemma~\ref{lem:code-nw-oracle} gives $T(\widetilde V-V_T)=o_p(1)$.
Since $TV_T\le C$, it also gives $T\widetilde V=O_p(1)$.
The centering condition is $H_TR_T=o_p(1)$, so Lemma~\ref{lem:code-nw-centering} implies
\[
 T\{\widehat V(\widehat\mu)-V_T\}=o_p(1).
\]
Dividing by $TV_T$, which is bounded away from zero, proves relative consistency.
Combining this result with the CLT and Slutsky's theorem proves studentization and the stated coverage for $\theta_T=\E[\widehat\tau_0]$.\qed

\subsubsection{Proof of Proposition~\ref{prop:code-nw-uncentered}}
\label{app:code-uncentered}

We now use the same oracle estimator to analyze $\widehat V(0)$.
Let $\mu=(\mu_1,\ldots,\mu_T)^\top$ and retain the main-text notation $Q_T=T^{-1}\mu^\top K_T\mu$.
Equation~\eqref{eq:code-bartlett-psd} implies $Q_T\ge0$.

Expanding $\psi=\varepsilon+\mu$ gives
\[
 T\{\widehat V(0)-V_T\}=Q_T+T(\widetilde V-V_T)+\frac2T\mu^\top K_T\varepsilon.
\]
The oracle error is $o_p(1)$ by Lemma~\ref{lem:code-nw-oracle}.
To control the remaining cross term, let $\Sigma_T=\Cov(\varepsilon)$.
Lemma~\ref{lem:code-score-products} gives uniformly bounded absolute covariance row sums, hence $\|\Sigma_T\|_{\mathrm{op}}\le C$.
Since $\|K_T\|_{\mathrm{op}}\le H_T$ and the score means are bounded,
\[
 \Var\!\left(\frac1T\mu^\top K_T\varepsilon\right)
 \le\frac C{T^2}\|K_T\mu\|_2^2
 \le\frac{CH_T^2}{T^2}\|\mu\|_2^2
 \le C\frac{H_T^2}{T}\longrightarrow0.
\]
The cross term has expectation zero, so this proves~\eqref{eq:code-nw-uncentered}.

Because $0<c\le TV_T\le C$ for all sufficiently large $T$, division by $TV_T$ yields
\[
 \frac{\widehat V(0)}{V_T}=1+\frac{Q_T}{TV_T}+o_p(1).
\]
Nonnegativity of $Q_T$ gives $\mathbb P\{\widehat V(0)\ge(1-\eta)V_T\}\to1$ for every $\eta>0$.
The same display and the lower and upper bounds on $TV_T$ show that relative consistency holds if and only if $Q_T\to0$.

For coverage, fix $0<\eta<1$ and combine the one-sided variance bound with the CLT.
If $\zeta\sim N(0,1)$, then
\begin{align*}
 \liminf_{T\to\infty}\mathbb P\!\left\{
 |\widehat\tau_f-\theta_T|\le z_{1-\alpha/2}\sqrt{\widehat V(0)}\right\}
 \ge\mathbb P\!\left\{|\zeta|\le z_{1-\alpha/2}\sqrt{1-\eta}\right\}.
\end{align*}
Letting $\eta\downarrow0$ proves asymptotic coverage at least $1-\alpha$.
No independence between the point estimator and its estimated variance is needed.\qed

\section{Supplementary results and implementation}
\label{app:code-supplement}

In this appendix, we provide an example of two-sided truncation, discuss practical choices for bandwidth and centering, and extend our inference results to more general learned predictors.
We also discuss further properties of the uncentered variance estimator and its connection to the Neyman Jackknife.
Throughout, we use the notation and sampling conventions of Appendix~\ref{app:code-inference} and treat $k$, $\ell$, and $D$ as fixed in the asymptotic analysis.

\subsection{Illustration of two-sided truncation}
\label{app:code-truncation-illustration}

To better understand the role of two-sided truncation, we illustrate which assignment--outcome contributions are retained by the estimator.

\begin{example}[Matrix illustration of two-sided truncation]
\label{ex:code-matrix}
Let $h_{t,u}=\E[Z_tY_u]$ denote the effect of the treatment assignment at time $t$ on the outcome associated with time $u$.
Under independent Bernoulli$(1/2)$ randomization, we have
\[
    h_{t,u}=\E[Y_u\mid W_t=1]-\E[Y_u\mid W_t=0].
\]
We can represent these effects as a $T\times T$ matrix $(h_{t,u})$, where each row corresponds to a treatment assignment and each column corresponds to an outcome.
The policy gradient in~\eqref{eq:code-gradient} is the sum of all entries of this matrix, divided by $T$.
Two-sided truncation retains only the entries satisfying $t-\ell\le u\le t+k$.

For example, consider $T=6$, $k=2$, and $\ell=1$.
The entries retained by the estimator are
\[
 \begin{array}{c|cccccc}
       &Y_1&Y_2&Y_3&Y_4&Y_5&Y_6\\\hline
 Z_1   &h_{1,1}&h_{1,2}&h_{1,3}&\cdot&\cdot&\cdot\\
 Z_2   &\mathbf{h}_{2,1}&h_{2,2}&h_{2,3}&h_{2,4}&\cdot&\cdot\\
 Z_3   &\cdot&\mathbf{h}_{3,2}&h_{3,3}&h_{3,4}&h_{3,5}&\cdot\\
 Z_4   &\cdot&\cdot&\mathbf{h}_{4,3}&h_{4,4}&h_{4,5}&h_{4,6}\\
 Z_5   &\cdot&\cdot&\cdot&\mathbf{h}_{5,4}&h_{5,5}&h_{5,6}\\
 Z_6   &\cdot&\cdot&\cdot&\cdot&\mathbf{h}_{6,5}&h_{6,6}
 \end{array}
\]
The entries on the main diagonal capture the effects of treatment assignments on contemporaneous outcomes, while the entries above the diagonal capture their effects on subsequent outcomes.
The bold entries below the diagonal capture the effects of later assignments on earlier outcomes that remain unresolved.
For example, $h_{2,1}$ captures the effect of assignment $W_2$ on outcome $Y_1$, which may arise if an order accepted during interval $1$ is still awaiting a batching decision during interval $2$.
The dots indicate entries omitted by truncation, which are not necessarily zero.
Summing the retained entries and dividing by $T$ gives the expectation of the truncated estimator $\E[\widehat\tau_0]$, as in~\eqref{eq:code-truncated-target}.
\end{example}

\subsection{Bandwidth and centering choices}
\label{app:code-centering}

In this subsection, we discuss how to choose the bandwidth $H_T$ and estimate the score means $\mu_t$ to satisfy the conditions in Theorem~\ref{thm:code-inference}.

\paragraph*{Bandwidth choice}
One possible choice that satisfies our theoretical conditions is
\[
    H_T=\min\left\{T,\max\left\{k+\ell+3,\left\lceil T^{1/3}\right\rceil\right\}\right\}.
\]
For fixed $k$ and $\ell$, we have $H_T\asymp T^{1/3}$, so that $H_T\to\infty$ and $H_T^2/T=O(T^{-1/3})\to0$.
The upper bound of $T$ ensures that the bandwidth does not exceed the experiment length and becomes irrelevant as $T$ increases.
The lower bound of $k+\ell+3$ accounts for the overlap between truncated return windows, with some additional room for temporal dependence beyond these windows.
Note that this choice satisfies the asymptotic bandwidth conditions but does not guarantee coverage for a particular finite experiment or justify keeping the bandwidth fixed as $T$ increases.

\paragraph*{Global centering}
We next consider several ways to estimate the score means under Assumption~\ref{ass:code-inference}.
Unlike the predictive baseline $f_t$, the estimates $\widehat\mu_t$ are used only for variance estimation and can therefore be constructed using data from the entire experiment.

The simplest approach is to center all scores by their sample mean, i.e., $\widehat\mu_t=\widehat\tau_f$ for every $t$.
In this case, we have
\[
    \frac1T\sum_t(\widehat\tau_f-\mu_t)^2
    =\frac1T\sum_t(\mu_t-\theta_T)^2+(\widehat\tau_f-\theta_T)^2.
\]
The first term measures how much the score means vary over time, while the second measures the error in estimating their average.
By Lemma~\ref{lem:code-score-products}, the second term is $O_p(T^{-1})$.
Thus, under the mean-stability condition in~\eqref{eq:code-mean-stability} and $H_T/T\to0$, we have $H_TR_T\xrightarrow{p}0$, as required by Theorem~\ref{thm:code-inference}.

\paragraph*{Local centering}
When the score means vary gradually over time, we can estimate them by averaging scores over nearby periods.
Specifically, suppose that $\mu_t=m_T(t/T)$, where the functions $m_T$ are uniformly bounded and uniformly Lipschitz.
For a deterministic integer window radius $1\le b_T<T$, define
\[
    N_t=\{s\in[T]:|s-t|\le b_T\},\qquad
    \widehat\mu_t=\frac1{|N_t|}\sum_{s\in N_t}\psi_s.
\]
By the summability of the score covariances, we have $\Var(\widehat\mu_t)\le C/b_T$.
Meanwhile, the Lipschitz condition implies that $|\E[\widehat\mu_t]-\mu_t|\le Cb_T/T$.
Combining the variance and squared bias gives
\begin{equation}
    \E\!\left[\frac1T\sum_t(\widehat\mu_t-\mu_t)^2\right]\le C\left\{\frac1{b_T}+\left(\frac{b_T}{T}\right)^2\right\}.
    \label{eq:code-local-centering}
\end{equation}
This bound illustrates the usual bias--variance trade-off in local averaging: a larger window reduces the variance of the estimated mean but may introduce more bias as the score means change over time.
In particular, the mean-estimation condition in~\eqref{eq:code-hac-conditions} holds if $H_T\{b_T^{-1}+(b_T/T)^2\}\to0$.
For example, choosing $H_T\asymp T^{1/3}$ and $b_T\asymp T^{2/3}$ satisfies both this condition and the bandwidth conditions in Theorem~\ref{thm:code-inference}.
Imposing a fixed lower bound on $H_T$ based on the overlap of the return windows does not affect this conclusion.

The same conclusion holds if the score means deviate from the smooth representation at a fixed number of boundary periods, provided that these deviations are bounded.
To see this, note that the local averaging matrix has row sums equal to one and uniformly bounded column sums, and hence has a bounded operator norm.
A bounded perturbation at a fixed number of indices therefore contributes at most $O(T^{-1})$ to the average squared bias, up to a constant factor in the original bound.
We note that the smoothness of the score means is an additional assumption and does not follow from geometric mixing.

\paragraph*{Seasonal centering}
In marketplaces with recurring seasonal patterns, another approach is to average scores across periods belonging to the same seasonal class, such as the same hour of the day or day of the week.
Formally, suppose that a deterministic classification $c(t)\in\{1,\ldots,J_T\}$ satisfies $\mu_t=m_{c(t),T}$.
We estimate each class mean by averaging the scores within that class and use this average as $\widehat\mu_t$.
For a nonempty class containing $n_j$ periods, Lemma~\ref{lem:code-score-products} implies that the variance of its sample mean is at most $C/n_j$, even if these periods are not consecutive.
Summing the mean-squared errors across all classes, weighted by their respective sizes, gives an average mean-squared error of at most $CJ_T/T$.
Thus, the mean-estimation condition holds whenever $H_TJ_T/T\to0$.
As with local centering, this approach relies on an additional assumption about the score means, namely that they are equal across periods within the same seasonal class.

\subsection{Inference with learned predictors}
\label{app:code-fitted-predictors}

We first illustrate why predictability of the augmentation function alone is not sufficient for asymptotic normality.
We then show how our inference results with centered variance estimation can be extended to predictors that depend on a more general history.

\paragraph*{Why predictability alone is insufficient}
Consider a one-state system with $Y_t\equiv1$ and $k=\ell=D=0$.
Let $f_1=0$ and $f_t=\frac12\mathbf1\{W_1=1\}$ for $t\ge2$.
Note that this predictor is bounded and predictable, but its value depends on the first treatment assignment throughout the experiment.
Conditional on $W_1=0$ and $W_1=1$, the limiting distributions of $\sqrt T\,\widehat\tau_f$ are $N(0,4)$ and $N(0,1)$, respectively.
The unconditional limiting distribution is therefore a mixture of two normal distributions, $\frac12N(0,4)+\frac12N(0,1)$.
Since $TV_T\to5/2$, dividing by the true standard deviation does not yield a standard normal limit.

This example shows that even when the underlying marketplace state mixes, a predictor may introduce dependence on past assignments that persists throughout the experiment.
Thus, state mixing and predictability alone are not sufficient for the central limit theorem in~\eqref{eq:code-clt}.

\paragraph*{Approximation by a regular reference predictor}
Recall that Proposition~\ref{prop:code-score-mixing} establishes boundedness and geometric mixing of the augmented scores for bounded finite-memory predictors.
This result also applies to predictors trained on independent data, provided that the conditions hold conditional on the training data.
For more general learned predictors, however, it may be difficult to verify the mixing condition directly.
An alternative is to show that the learned predictor is sufficiently close to a reference predictor whose augmented scores satisfy Assumption~\ref{ass:code-inference}.
The following proposition formalizes this idea and establishes conditions under which the inference results in Theorem~\ref{thm:code-inference} continue to hold.
Note that the reference predictor need not be the conditional-mean predictor or the variance-optimal baseline.

\begin{proposition}[Transfer from a regular reference predictor]
\label{prop:code-predictor-transfer}
Let $f_t^\circ$ be a reference predictor whose scores satisfy Assumption~\ref{ass:code-inference}.
Suppose $f_t$ and $f_t^\circ$ are measurable before $W_t$ in a common increasing filtration satisfying Assumption~\ref{ass:code-adjustment}, and
\begin{equation}
 \frac{H_T}{T}\sum_{t=1}^T\E[(f_t-f_t^\circ)^2]\longrightarrow0.
 \label{eq:code-predictor-approximation}
\end{equation}
Under the bandwidth and centering conditions in~\eqref{eq:code-hac-conditions}, the CLT, relative variance consistency, and studentized conclusions of Theorem~\ref{thm:code-inference} hold for the actual predictor $f_t$.
\end{proposition}

\subsubsection{Proof of Proposition~\ref{prop:code-predictor-transfer}}
\label{app:code-predictor-transfer-proof}
Set $e_t=f_t-f_t^\circ$ and $V_T^\circ=\Var(\widehat\tau_{f^\circ})$.
Conditional randomization makes the controls $Z_te_t$ mean zero and orthogonal across time, as in~\eqref{eq:code-control-variance}.
Consequently,
\begin{equation}
 \E\!\left[\left\{\sqrt T(\widehat\tau_f-\widehat\tau_{f^\circ})\right\}^2\right]=\frac4T\sum_t\E[e_t^2]\longrightarrow0.
 \label{eq:code-predictor-transfer}
\end{equation}
The two score sequences also have the same time-specific means because $\E[Z_te_t]=0$.
By the triangle inequality for standard deviations,
\[
 \sqrt T\,\left|\sqrt{V_T}-\sqrt{V_T^\circ}\right|\le\left(\frac4T\sum_t\E[e_t^2]\right)^{1/2}\longrightarrow0.
\]
The reference variance satisfies $0<c\le TV_T^\circ\le C$, so $T(V_T-V_T^\circ)\to0$ and $V_T/V_T^\circ\to1$.
Combining these relations with~\eqref{eq:code-predictor-transfer} transfers the CLT to the actual estimator.

For the variance estimates, use the same centering estimates for both score sequences and let $\widehat V^\circ(\widehat\mu)$ denote the reference estimator.
The score perturbation is $\Delta_t=-Z_te_t$.
Its Bartlett quadratic form satisfies
\[
 B_T:=\frac1T\Delta^\top K_T\Delta\le\frac{4H_T}{T}\sum_t e_t^2=o_p(1)
\]
by~\eqref{eq:code-predictor-approximation} and Markov's inequality.
The same positive-semidefinite perturbation argument as in Lemma~\ref{lem:code-nw-centering} gives
\[
 \left|T\{\widehat V(\widehat\mu)-\widehat V^\circ(\widehat\mu)\}\right|\le2\sqrt{T\widehat V^\circ(\widehat\mu)\,B_T}+B_T=o_p(1),
\]
where $T\widehat V^\circ(\widehat\mu)=O_p(1)$ follows from the reference theorem.
The reference consistency result and $T(V_T-V_T^\circ)\to0$ now give relative variance consistency for the actual predictor.
Slutsky's theorem completes the studentized conclusion.\qed

The CLT transfer alone requires only $T^{-1}\sum_t\E[(f_t-f_t^\circ)^2]\to0$.
The factor $H_T$ controls the additional perturbation of the centered variance estimate.
This proposition concerns $\widehat V(\widehat\mu)$ in Theorem~\ref{thm:code-inference}.
Applying Proposition~\ref{prop:code-nw-uncentered} to the actual predictor requires its assumptions for the actual augmented scores.

Independent training or predictable online fitting can preserve the required conditional randomization, but neither establishes the approximation condition by itself.
Ordinary random folds within the same trajectory may use future outcomes affected by $W_t$ and therefore need not preserve conditional randomization.
Such fitting procedures require a separate dependence argument.
These restrictions concern the predictive baseline used in the point estimator.

\subsection{Further properties of the uncentered estimator}
\label{app:code-uncentered-properties}

\emph{Finite-sample expectation.}
Using the notation in Appendix~\ref{app:code-inference}, we can express the finite-sample bias of the uncentered variance estimator as
\begin{equation}
\begin{split}
    T^2\{\E[\widehat V(0)]-V_T\}
    ={}&TQ_T-\sum_{0<|t-s|<H_T}\frac{|t-s|}{H_T}c_{s,t}-\sum_{|t-s|\ge H_T}c_{s,t},
\end{split}
\label{eq:nw-bias}
\end{equation}
where $c_{s,t}=\Cov(\psi_s,\psi_t)$.
The three terms correspond to the effects of leaving the scores uncentered, downweighting covariances within the bandwidth, and omitting covariances beyond the bandwidth, respectively.
Although the first term is always nonnegative, the remaining two terms can have either sign.
Thus, the uncentered estimator is not necessarily conservative in expectation for a fixed bandwidth.
Moreover, conservativeness in expectation alone does not guarantee conservative confidence intervals.
In Proposition~\ref{prop:code-nw-uncentered}, we instead establish a probabilistic lower bound on the variance estimate itself as the bandwidth grows with $T$.

\paragraph*{Constant means and the sharp null}
To better understand the effect of leaving the scores uncentered, consider the case where $\mu_t=\mu\ne0$ for all $t$.
For $H_T\le T$, we have
\[
    Q_T=\mu^2\left\{H_T-\frac{H_T^2-1}{3T}\right\}\sim H_T\mu^2
\]
under the bandwidth conditions in Proposition~\ref{prop:code-nw-uncentered}.
Even when the score means are constant over time, the variance inflation relative to the true variance increases with the bandwidth.
This example illustrates why the uncentered estimator can yield conservative confidence intervals without being relatively consistent.

On the other hand, when $\mu_t=0$ for all $t$ and $c_{s,t}=0$ for all $s\ne t$, all three terms in~\eqref{eq:nw-bias} vanish, and the uncentered variance estimator is exactly unbiased for any bandwidth.
This occurs, for example, under the design-based sharp null when the outcome trajectory is fixed and the predictive baselines remain predictable under rerandomization.
Note, however, that unbiased variance estimation in this setting does not by itself guarantee a normal approximation or valid finite-sample confidence intervals.

\subsection{Connection to the Neyman Jackknife}
\label{app:code-nw-jackknife}

Our approach shares two features with the Neyman Jackknife of \citet{park2026neyman}, namely the argument for conservative inference and the construction of the variance estimator.

\paragraph*{Conservative inference}
Let $V$ denote the design-based variance of the point estimator in \citet{park2026neyman}. Their argument relies on showing that
$$
    \E[\widehat V_{\mathrm{NJ}}]\ge V,
    \qquad
    \frac{\widehat V_{\mathrm{NJ}}}{\E[\widehat V_{\mathrm{NJ}}]}\xrightarrow{p}1,
$$
which together imply that $\mathbb P\{\widehat V_{\mathrm{NJ}}\ge(1-\eta)V\}\to1$ for any $\eta>0$. Their concentration and central limit results rely on bounded inverse-propensity-weighted scores, restrictions on network interference and neighborhood sizes, nondegenerate variance, and a growing number of partition elements. Under geometric strong mixing of the augmented scores (Assumption~\ref{ass:code-inference}), we obtain the same one-sided guarantee from the decomposition
$$
    \frac{\widehat V(0)}{V_T}=1+\frac{Q_T}{TV_T}+o_p(1),
    \qquad Q_T\ge0.
$$
In both settings, this guarantee, together with a central limit theorem for the point estimator, yields asymptotically conservative coverage without requiring consistent variance estimation.

\paragraph*{Variance estimation}
The connection between the two estimators is particularly transparent under Bernoulli randomization and exact $M$-hop interference on a cycle of $n$ units. In this setting, deleting a block of $s$ consecutive assignments requires excluding $b=s+2M$ outcomes to account for interference on either side of the block. For $b\le n/2$, the Neyman Jackknife estimator of \citet{park2026neyman} can be written as
$$
    \widehat V_{\mathrm{NJ}}
    =\frac{b}{s}\left(\frac{n}{n-b}\right)^2
    \widehat V_{\mathrm{NW,circ}},
$$
where $\widehat V_{\mathrm{NW,circ}}$ is the Newey--West estimator with sample-mean centering, circular Bartlett weights, and bandwidth $b$. As in \eqref{eq:code-bartlett-psd}, the Bartlett weights arise from summing squared overlapping block sums. The two correction factors account for the additional outcomes excluded due to interference and the normalization over the remaining units, respectively. Both converge to one when $M/s\to0$ and $s/n\to0$.

Our estimator uses the same Bartlett weighting scheme but leaves the augmented scores uncentered. Moreover, we work with a linear time index and allow temporal dependence to decay gradually with lag. The finite-sample guarantees of \citet{park2026neyman} therefore do not directly extend to $\widehat V(0)$.

\subsection{Truncation diagnostics details}
\label{app:truncation-diagnostics}

\paragraph*{Per-minute decomposition}
Let $B$ be the number of minutes per assignment interval and $m_t=1+(t-1)B$ the first minute of interval $t$.
For an additive metric, let $y_m$ be the outcome attributed to minute $m$, so that $Y_u=\sum_{r=0}^{B-1}y_{m_u+r}$.
Set $y_m=0$ outside minutes $1,\ldots,TB$.
For fixed horizons $(k,\ell)$, the return in~\eqref{eq:code-return} is then
\[
    G_t=\sum_{j\in\mathcal J}y_{m_t+j},
    \qquad \mathcal J=\{-\ell B,\ldots,(k+1)B-1\}.
\]
For $j=-(T-1)B,\ldots,TB-1$, define
\begin{equation}
    \widehat h(j):=\frac1T\sum_{t=1}^T Z_t
    \left(y_{m_t+j}-\frac{f_t}{|\mathcal J|}\right),
    \qquad Z_t=2(2W_t-1).
    \label{eq:lag-contribution}
\end{equation}
We divide $f_t$ equally among all $|\mathcal J|=(k+\ell+1)B$ minutes, including zero-padded minutes.
Summing over the window subtracts $f_t$ once per assignment and recovers~\eqref{eq:ATPG}.
\[
    \sum_{j\in\mathcal J}\widehat h(j)
    =\frac1T\sum_{t=1}^T Z_t(G_t-f_t)=\widehat\tau_f.
\]
For $B=5$ and $(k,\ell)=(4,3)$, the \emph{before} and \emph{from} components sum the contributions over $j=-15,\ldots,-1$ and $j=0,\ldots,24$, respectively.

\paragraph*{Interpretation}
By~\eqref{eq:unbias}, subtracting $f_t/|\mathcal J|$ leaves the expectation at every lag unchanged.
Each interval lag $d$ with $|d|<T$ corresponds to one diagonal of the matrix in Example~\ref{ex:code-matrix}. Grouping the $B$ minutes at that lag gives
\[
    h(j):=\E[\widehat h(j)]=\frac1T\sum_{t=1}^T\E[Z_t y_{m_t+j}],
    \qquad
    \sum_{r=0}^{B-1}h(dB+r)=\frac1T\sum_{1\le t,t+d\le T}h_{t,t+d}.
\]
Summing over all interval lags gives $J'(1/2)$ by~\eqref{eq:code-gradient}.
Hence the omitted contributions satisfy
\[
    \sum_{j\notin\mathcal J}h(j)=J'(1/2)-\E[\widehat\tau_f].
\]
This identity isolates truncation error. The plots do not assess the error $J'(1/2)-\tau$ from approximating the GATE by the local policy gradient.

\paragraph*{Ratio metrics}
For ratio metrics, we first decompose the numerator and denominator separately. For example, the batch rate is the ratio of the number of batched trips to the number of completed trips. For each component $a\in\{\mathrm{num},\mathrm{den}\}$, we apply \eqref{eq:lag-contribution} to the minute-level outcomes $y_m^a$ and the corresponding baseline $f_t^a$, yielding per-minute contributions $\widehat h^a(j)$ and the ATPG estimate $\widehat\tau^a=\sum_{j\in\mathcal J}\widehat h^a(j)$.

Let $\bar Y^a=T^{-1}\sum_{u=1}^T Y_u^a$ denote the average outcome per interval and $\widehat R_{\mathrm{pool}}=\bar Y^{\mathrm{num}}/\bar Y^{\mathrm{den}}$ the pooled ratio, assuming $\bar Y^{\mathrm{den}}>0$. Using the delta method, we define the per-minute contribution to the ratio estimate as
\[
    \widehat h^R(j):=
    \frac{\widehat h^{\mathrm{num}}(j)-\widehat R_{\mathrm{pool}}\widehat h^{\mathrm{den}}(j)}{\bar Y^{\mathrm{den}}}.
\]
Since the same linearization applies at every lag, summing these contributions over the truncation window recovers the linearized ATPG estimate exactly,
\[
    \sum_{j\in\mathcal J}\widehat h^R(j)
    =\frac{\widehat\tau^{\mathrm{num}}-\widehat R_{\mathrm{pool}}\widehat\tau^{\mathrm{den}}}{\bar Y^{\mathrm{den}}}
    =:\widehat\tau^R.
\]
However, since $\widehat R_{\mathrm{pool}}$ and $\bar Y^{\mathrm{den}}$ are estimated using the full experimental sample, the unbiasedness argument for additive metrics does not directly extend to ratio metrics.

For both additive and ratio metrics, we express the per-minute contributions as percentages by normalizing them by the same estimated control level used to report the overall treatment effect.

\stopcontents[appendices]
\end{document}